\documentclass[%
reprint,
superscriptaddress,
amsmath,amssymb,
aps,
]{revtex4-2}
\usepackage{amsmath}
\usepackage[colorlinks=true, linkcolor=blue, citecolor=blue,urlcolor=blue]{hyperref}
\usepackage{natbib}
\usepackage[compress]{cleveref}
\crefname{equation}{eq.}{eqs.}
\Crefname{equation}{Eq.}{Eqs.}
\crefname{figure}{FIG.}{FIGs.}
\crefrangelabelformat{equation}{#3(#1)#4-#5(#2)#6}
\usepackage{mathrsfs}
\usepackage{diagbox}
\usepackage{dcolumn}
\usepackage{bm}
\usepackage{subfigure}
\usepackage{physics,comment}
\usepackage{float}
\usepackage{graphicx}
\usepackage{subcaption}
\usepackage[justification=justified, singlelinecheck=false]{caption}

\usepackage{dcolumn}
\usepackage{bm}

\begin{document}

	\title{Timelike tilted circular orbits around Kerr black holes, orbital precession frequencies and observational features}
	
	\author{Yu-Heng Shu}
	\affiliation{Department of Plasma Physics and Fusion Engineering, University of Science and Technology of China, Hefei 230026, People's Republic of China}
	\author{Jia-Hui Huang}%
\email{huangjh@m.scnu.edu.cn}
\affiliation{Key Laboratory of Atomic and Subatomic Structure and Quantum Control (Ministry of Education), Guangdong Basic Research Center of Excellence for Structure and Fundamental Interactions of Matter, School of Physics, South China Normal University, Guangzhou 510006, China}
\affiliation{Guangdong Provincial Key Laboratory of Quantum Engineering and Quantum Materials, Guangdong-Hong Kong Joint Laboratory of Quantum Matter, South China Normal University, Guangzhou 510006, China}
\affiliation{State Key Laboratory of Nuclear Physics and Technology, Institute of Quantum Matter, South China Normal University, Guangzhou 510006, China}
\affiliation{South China Center for Particle and Nuclear Physics, South China Normal University, Guangzhou 510006, China}

	\begin{abstract}
We consider the timelike spherical orbits around Kerr black holes and focus on the so-called tilted circular orbits with respect to the equatorial plane. We derive the analytical expressions for the energy and angular momentum of particles moving on the tilted orbits, and provide approximate analytical formulas for the radii of the tilted innermost circular orbits and last circular orbits. We also revisit the orbital precession of the tilted circular orbits and present approximate analytical formulas for the precession frequencies, particularly for orbits near the event horizon. The distortion of orbits in the near-horizon regime is illustrated and emphasized. Finally, the observational features of a hot spot moving on the tilted orbits and inspiral orbits are studied, and it is found that the time interval between the two consecutive flares is insensitive to the tilt and inclination angles. 
	\end{abstract}
	
	\maketitle

	\section{\label{sec:level1}Introduction}
	Black holes are typically accompanied by luminous accretion disks, which act as mirrors reflecting the physical properties of the central objects. In theoretical studies, the assumption of an equatorial disk greatly simplifies the problem. In reality, a host of intriguing phenomena arise when the disk is tilted. The misalignment between the disk angular momentum and the black-hole spin axis drives Lense–Thirring precession, which in turn triggers warp propagation across the disk and the subsequent onset of disk tearing. In geometrically thin disks, this process is further modulated by viscous dissipation, which ultimately produces the well-known Bardeen–Petterson alignment effect \cite{bardeen1975lense,nixon2012tearing,ivanov2024evolution}. Recent theoretical and numerical studies have refined our understanding of these misalignment-driven processes across a variety of models. This spans from strongly magnetized, geometrically thick disks that host standing shocks and partial Bardeen–Petterson alignment, to thin disks that are susceptible to warp-induced fragmentation into independently precessing annuli \cite{gupta2024shock,mckinney2013alignment,raj2021disk,bollimpalli2024truncated}. Observations now provide compelling, multi-wavelength evidence for the existence of inclined, precessing accretion flows across a wide range of black hole mass scales. Examples include the well-measured $\simeq$11-year jet precession in M87, the helical jet morphology in OJ 287, and high-frequency quasi-periodic oscillations in Galactic X-ray binaries such as Swift J1727.8-1613 and Cygnus X-1 \cite{cui2025co,cui2023precessing,britzen2017oj287,ma2025testing,stella1998lense}. Tilted accretion disks therefore constitute a uniquely powerful observational diagnostic for probing strong field gravity and testing the general-relativistic frame-dragging effect in the immediate vicinity of a Kerr black hole.
	
Beyond the global large-scale dynamics of tilted accretion disks, transient localized brightenings-often referred to as hot spots-have emerged as critical probes of the innermost accretion flow and the near-horizon spacetime geometry. Observations reveal that hot spots manifest as transient high-flux events. The most striking examples are the near-infrared flares of Sagittarius A* (Sgr A*) detected by GRAVITY and the James Webb Space Telescope, whose orbital motion and polarization evolution directly confirm incandescent material orbiting at $\simeq$ 9 gravitational radius from the event horizon \cite{von2025first,yfantis2024hot,abuter2018detection}. Theoretically, hot spots represent the luminous imprints of complex magnetohydrodynamic interactions. Global three-dimensional general relativistic magnetohydrodynamic simulations demonstrate that hot spots driven by interchange instabilities exhibit scales, temperatures, and surface filling factors that depend sensitively on the black hole spin and magnetic-field topology \cite{ripperda2020magnetic,jiang2024dynamics,dexter2020parameter,chael2025survey}.
	
Timelike geodesics near a black hole play important roles in modeling the disk evolution and hot spot orbital motion. Their study remains an active research area, among which equatorial circular and non-equatorial circular (spherical) orbits have long occupied a central position \cite{kennefick1998stability,compere2020near,tursunov2016circular,levin2008periodic,tomizawa2021stable,shu2025circular}. 
In Kerr spacetime, Ref.\cite{shakura1987geodesics} provides analytical expressions for the specific energy and specific angular momentum of massive particles moving on equatorial circular orbits at a fixed Boyer-Lindquist radius. Extending these results to generic spherical orbits proves highly nontrivial, owing to the complexity of the algebraic equations governing the particle's energy and angular momentum \cite{al2024tilted}. In \cite{al2024tilted}, the author studied the tilted innermost stable circular orbits (TISCOs) and the last circular orbits (LCOs), and an approximate expression for the azimuthal precession speed of an orbit was proposed. However, it is found that this approximate expression only works well for orbits sufficiently far from the event horizon. In this paper, we mainly investigate tilted orbits around Kerr black holes and address the aforementioned problems. We additionally consider the observational signatures of hot spots following tilted and inspiral orbits.

The remainder of this paper is organized as follows. In Sec.\uppercase\expandafter{\romannumeral2}, we first present a novel approach to obtain the analytical expressions for the energy and angular momentum of massive particles moving on tilted circular orbits, then derive analytical relations for parameters of TISCOs and LCOs. In Sec. \uppercase\expandafter{\romannumeral3}, we derive and discuss the new expressions for the precession frequencies of tilted orbits. In Sec.\uppercase\expandafter{\romannumeral4}, we consider the observed trajectories and fluxes for hot spots moving on tilted circular orbits and inspiral orbits. Finally, we summarize the results in Sec.\uppercase\expandafter{\romannumeral5}.

\section{Analytical relations for parameters of TISCOs and LCOs}
	We first review the geodesic motion of a massive particle around a Kerr black hole, following the notation of \cite{al2024tilted}. We adopt the geometric unit where $ G=c=1 $, and the metric signature is $(-,+,+,+)$. In the Boyer-Lindquist coordinates, the Kerr metric takes the following form:	
	\begin{align}
ds^{2}&=-dt^{2}+\frac{\Sigma}{\Delta}dr^{2}+\Sigma d\theta^{2}+(r^2+a^2)\sin^2\theta\\&+\frac{2 M r}{\Sigma}\left(a\sin^2\theta d\phi-dt\right)^2,
    \end{align}
where $\Sigma=r^{2}+a^{2}\cos^{2}\theta, \Delta=r^{2}-2Mr+a^{2}.$ $M$ is the mass of the black hole and $a$ is the angular momentum per unit mass of the black hole.
	
For Kerr spacetime, there are two Killing vectors $\zeta_{(t)}=\partial_t$ and $\zeta_{(\phi)}=\partial_\phi$. A massive particle with mass $m_0$ moving in this background carries two conserved quantities along the geodesics. They are the specific energy $\mathcal{E}$ and the specific angular momentum $\mathcal{L}$, defined as  
	\begin{equation}
	  \mathcal{E}=-p_{\mu}\zeta_{(t)}^{\mu}/m_{0},~\mathcal{L}=p_{\mu}\zeta_{(\phi)}^{\mu}/m_{0},
	\end{equation}
where $p_{\mu}=m_{0}u_{\mu}$ is the particle's 4-momentum. We consider a particle of unit mass without loss of generality. Below, energy (angular momentum) denotes its specific counterpart. We always assume the particle's angular momentum $\mathcal{L}>0$, and then $a<0$ indicates retrograde motion and $a>0$ indicates prograde motion. 

The geodesic motion of the particle is governed by the following equations
\begin{align}
	\dot{t} &= \mathcal{E} + \frac{2Mr[(r^2+a^2)\mathcal{E}-a\mathcal{L}]}{\Delta \Sigma},  \\
	\dot{\phi} &= \frac{\mathcal{L}}{\Sigma \sin^2\theta} + \frac{a(2Mr\mathcal{E}-a\mathcal{L})}{\Delta \Sigma}, \\
	\Sigma^2 \dot{r}^2 &= [(r^2+a^2)\mathcal{E}-a\mathcal{L}]^2 - \Delta(r^2+\mathcal{K}), \label{eqr}\\
	\Sigma^2 \dot{\theta}^2 &= \mathcal{K} - a^2 \cos^2\theta - \left( a\mathcal{E}\sin\theta - \frac{\mathcal{L}}{\sin\theta} \right)^2, \label{Vtheta}
\end{align}
where $\mathcal{K}$ is the Carter constant \cite{PhysRev.174.1559}, which is related to a rank-two symmetric Killing tensor.
According to the radial equation of motion \eqref{eqr}, we define the radial effective potential, $R(r;a,\mathcal{E},\mathcal{L},\mathcal{K})=[(r^2+a^2)\mathcal{E}-a\mathcal{L}]^2-\Delta(r^2+\mathcal{K}).$
A spherical orbit is a geodesic orbit with constant coordinate $r$. Its radius is determined by the conditions $R(r;a,\mathcal{E},\mathcal{L},\mathcal{K})=0$ and $\partial_r R(r;a,\mathcal{E},\mathcal{L},\mathcal{K})=0$, which are
	\begin{align}	
		0&=[(r^{2}+a^{2})\mathcal{E}-a\mathcal{L}]^{2}-\Delta(r^{2}+\mathcal{K}),	\label{circondition1}\\
		0&=2r\mathcal{E}[(r^{2}+a^{2})\mathcal{E}-a\mathcal{L}]-r\Delta-(r-M)(r^{2}+\mathcal{K}).
		\label{circondition2}
	\end{align}
In the equatorial plane, a spherical orbit reduces to a circular orbit. For a general spherical orbit,
the polar coordinate $\theta$ oscillates between the turning points $\theta_{-}=\frac{\pi}{2}-\xi$ and $\theta_{+}=\frac{\pi}{2}+\xi$, where $\xi$ is the tilt angle relative to the equatorial plane. \Cref{Vtheta} determines this angle through
	\begin{equation}
		\mathcal{K}=a^2\sin^2\xi+\left(a\mathcal{E}\cos\xi-\frac{\mathcal{L}}{\cos\xi}\right)^2.\label{kc}
	\end{equation}
	
\begin{figure*}[htb]
		\centering
		\subfigure[]{
			\begin{minipage}[t]{0.3\textwidth}
				\centering
				\includegraphics[scale=0.35]{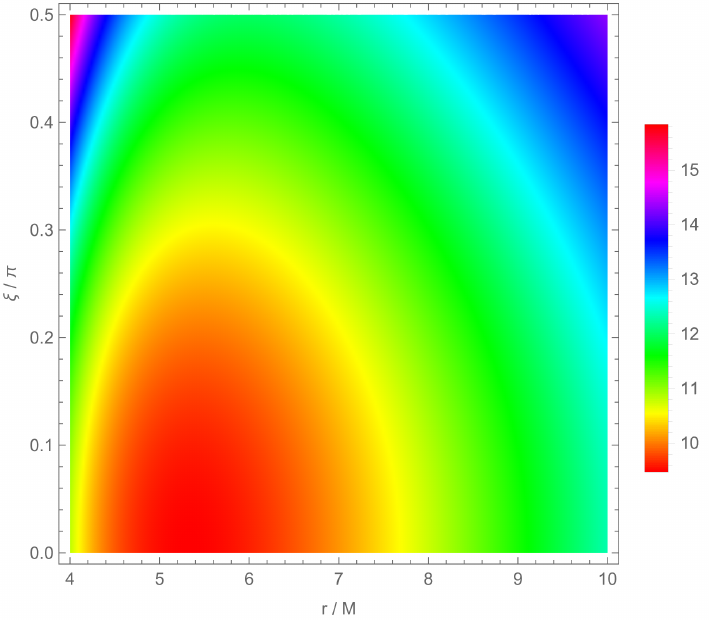}
			\end{minipage}
		}
		\hfill
		\centering
		\subfigure[]{
			\begin{minipage}[t]{0.3\textwidth}
				\centering
				\includegraphics[scale=0.35]{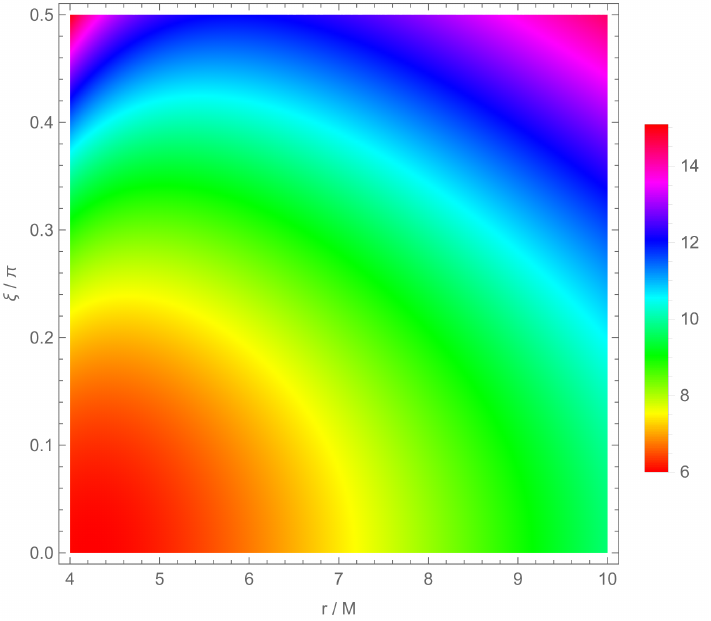}
			\end{minipage}
		}
		\hfill
		\subfigure[]{
			\begin{minipage}[t]{0.3\textwidth}
				\centering
				\includegraphics[scale=0.35]{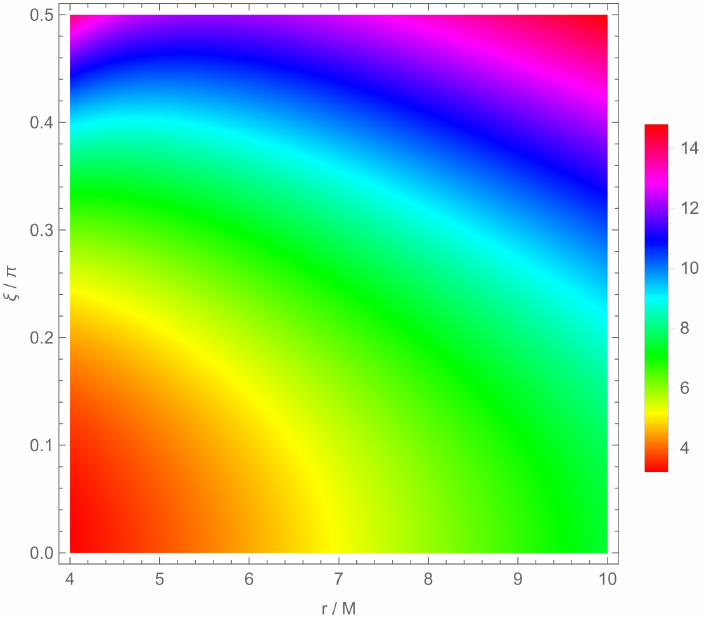}
			\end{minipage}
		}
		\centering
		\caption{Values of Carter constant $\mathcal{K}$ for prograde motion when $0 <\xi<\frac{\pi}{2}$ and $4 M<r<10 M$. $a=0.2 M, 0.5M $ and $0.8M$ for the left, middle and right panels, respectively.}
	\label{k-po}
	\end{figure*}

\begin{figure*}[htb]
		\centering
		\subfigure[]{
			\begin{minipage}[t]{0.3\textwidth}
				\centering
				\includegraphics[scale=0.35]{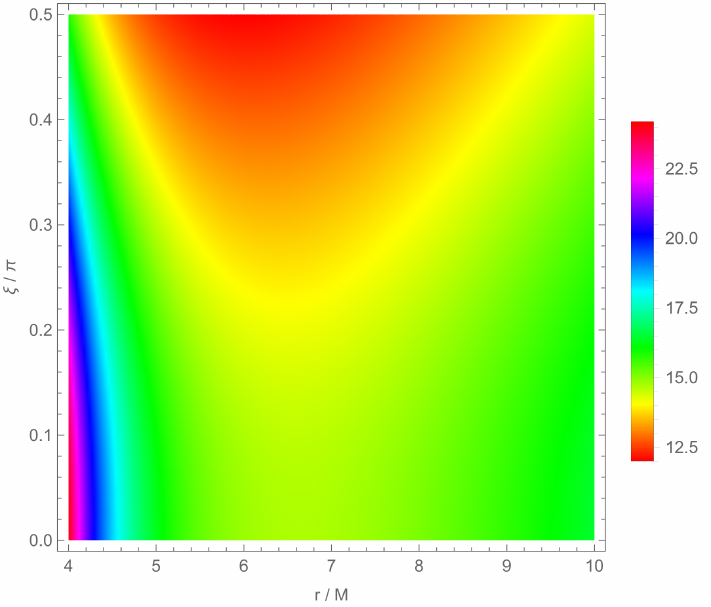}
			\end{minipage}
		}
		\hfill
		\centering
		\subfigure[]{
			\begin{minipage}[t]{0.3\textwidth}
				\centering
				\includegraphics[scale=0.35]{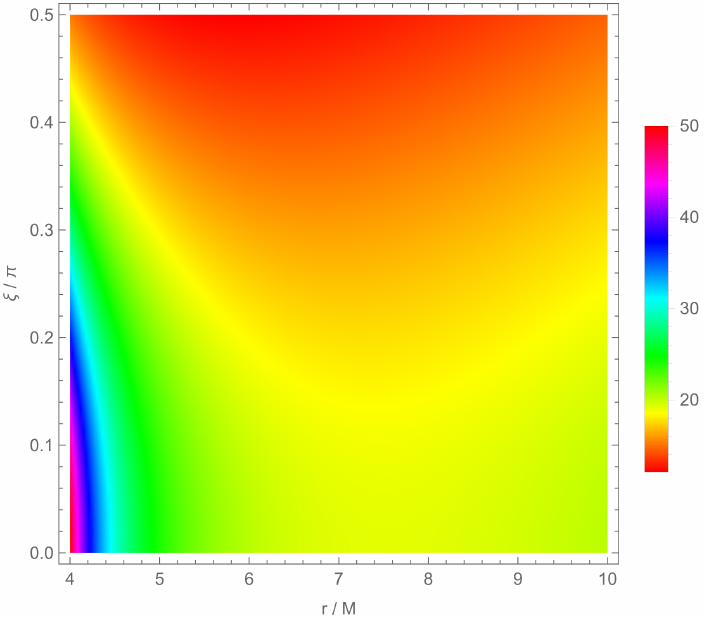}
			\end{minipage}
		}
		\hfill
		\subfigure[]{
			\begin{minipage}[t]{0.3\textwidth}
				\centering
				\includegraphics[scale=0.35]{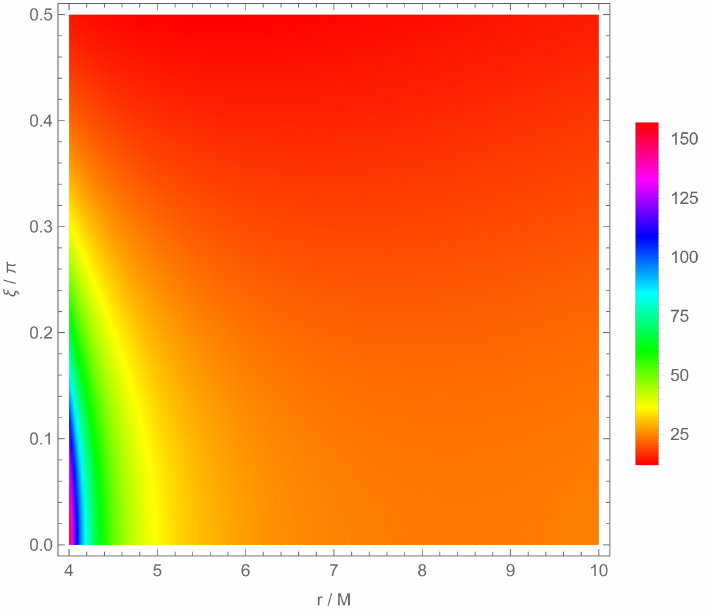}
			\end{minipage}
		}
		\centering
		\caption{Values of Carter constant $\mathcal{K}$ for retrograde motion when $0 <\xi<\frac{\pi}{2}$ and $4 M<r<10 M$. $a=-0.2 M, -0.5M $ and $-0.8M$ for the left, middle and right panels, respectively.}
	\label{k-ne}
	\end{figure*}

Analyzing the geodesic equation yields the energy and angular momentum of a particle on a spherical orbit of radius $r$ and tilt angle $\xi$ \cite{shakura1987geodesics}. We propose a new method to obtain analytical expressions for $\mathcal{E}$ and $\mathcal{L}$ by Solving \Cref{circondition1,circondition2,kc}. We find that they can be expressed as
	\begin{align}
		\mathcal{E}=\frac{e_0}{p}+e_1~ p,~~
		\mathcal{L}=\frac{l_0}{p}+l_1~ p,\label{e-and-l}
	\end{align}
	where
	\begin{align*}
	 &l_0=\frac{\Delta  (\Delta +2 M r)}{2 a}, l_1=\frac{2 M r (r-M)-(M+r)\Delta}{2 a r\Delta},\\
		&e_0=\frac{\Delta }{2}, e_1=\frac{r-M}{2r \Delta },~p=\sqrt{\Delta(r^{2}+\mathcal{K})}.
	\end{align*}
One can verify that the above expressions of $\mathcal{E}$ and $\mathcal{L}$ satisfy the conditions for a spherical orbit, \Cref{circondition1,circondition2}. Substituting \Cref{e-and-l} into \Cref{kc} and eliminating $\mathcal{K}$ with $p$ yield the following quadratic equation for $p^2$	
	\begin{equation}
	c_2 p^4+	c_1 p^2+ c_0 =0,
	\end{equation}	
	where
	\begin{align*}
		&c_2=a^2 e_1^2 \cos ^2\xi -2 a e_1 l_1+\frac{l_1^2}{\cos ^2\xi }-\frac{1}{\Delta },\\
		\begin{split}
			&c_1=	2 a^2 e_0 e_1 \cos ^2\xi +a^2 \sin ^2\xi \\
			&-2 a (e_0 l_1+l_0 e_1)+\frac{2 l_0  l_1}{\cos ^2\xi }+r^2,
			\end{split}\\
				&c_0=a^2 e_0^2 \cos ^2\xi -2 a e_0 l_0+\frac{l_0^2}{\cos ^2\xi }.
	\end{align*}
The solutions to this equation are	
		\begin{equation}\label{p^2}
	p^2_{\pm}=\frac{c_1\pm \sqrt{c_1^{2}-4c_2c_0}}{-2c_2},
	\end{equation}
where $"+"$ corresponds to the prograde case ($a>0$) and $"-"$ to the retrograde case ($a<0$). The corresponding energy and angular momentum are
	\begin{equation}\label{EandL}
		\mathcal{E}=\frac{e_0}{	p_{\pm}}+e_1~p_{\pm},~~ \mathcal{L}=\frac{l_0}{	p_{\pm}}+l_1~p_{\pm}.
	\end{equation}
These results are identical to the known solutions, except for the form of the expressions. \Cref{kc} also gives the Carter constant $\mathcal{K}$ as an analytical function of $r$ and the tilt angle $\xi$; we plot it for prograde and retrograde motion in Figs.\ref{k-po} and \ref{k-ne}, respectively. An equivalent definition is $Q=\mathcal{K}-(a\mathcal{E}- \mathcal{L})^2$, which vanishes for circular orbits in the equatorial plane.

Analogous to the innermost stable circular orbit (ISCO) in the equatorial plane, spherical orbits with a given tilt angle $\xi$ possesses an innermost stable member, i.e., TISCO \cite{al2024tilted}. Its radius $r_t$ follows from the additional condition $R^{''}(r)=0$, namely	
	\begin{equation}\label{circondition3}
		a(a+2\mathcal{E}\mathcal{L}-2a\mathcal{E}^2)+\mathcal{K}-6r[(\mathcal{E}^2-1)r+M]=0.
	\end{equation}
For a given tilt angle, \Cref{circondition1,circondition2,circondition3} determine the relation between $a$ and $r_t$. This system typically reduces to high-order polynomial equations in $a$ or $r$, precluding an exact analytical relation. 

\begin{figure}[htbp]
		\includegraphics[scale=0.8]{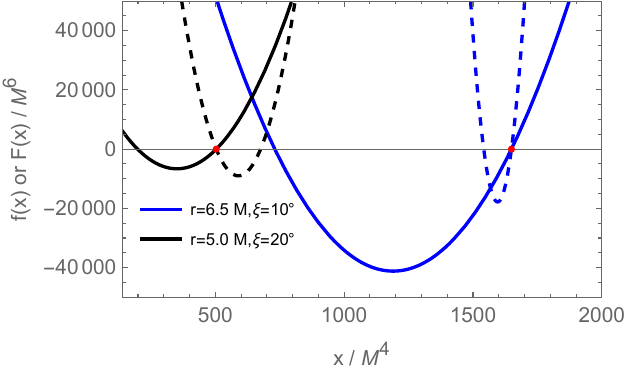}
		\caption{Solid and dashed lines represent $f(x)$ and $F(x)$, respectively. Red dots mark their common roots. Blue and black curves correspond to $a<0$ and $a>0$, respectively.}
		\label{fF_x}
	\end{figure}

\begin{figure}[thb]
		\includegraphics[scale=0.8]{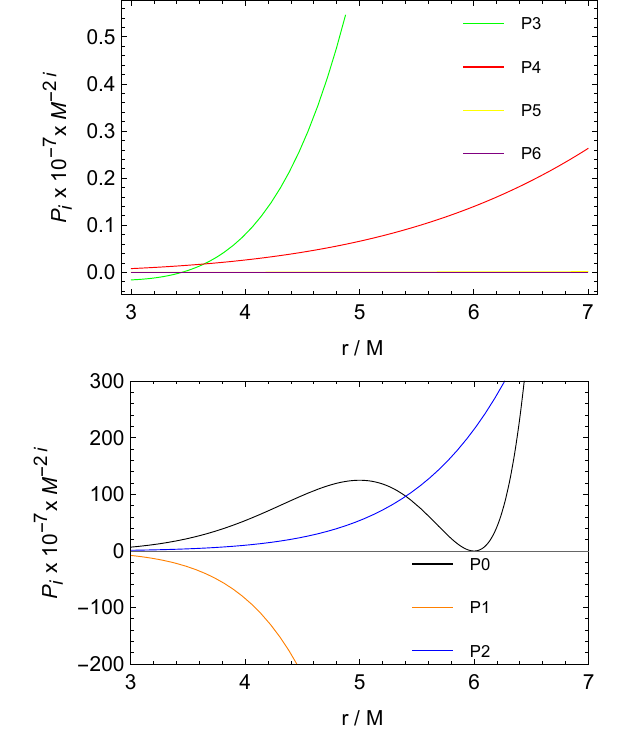}
		\caption{Values of the coefficients $P_0,...,P_6$ with $\xi=\frac{\pi}{3}$. Their values are scaled by a factor of $10^{-7}$ for convenient comparison of relative magnitudes.}
		\label{A0-6}
	\end{figure}

We propose a method to obtain an approximate analytical expression for this relation. From \Cref{circondition2,circondition3}, we obtain	
	\begin{eqnarray}
		\mathcal{E}_{}=\frac{\sqrt{a^2 r+M \left(\frac{x}{\Delta }-r^2\right)-5 M r^2+5 r^3-\Delta  r}}{2 r^{3/2}},\\\nonumber
	\end{eqnarray}
where $x = p^{2} =\Delta(r^2+\mathcal{K})$. Together with \Cref{e-and-l}, we obtain the following quadratic equation in $x$	
	\begin{equation}
		f(x)=f_2 x^2+f_1 x+ f_0 =0,
	\end{equation}	
	where
	\begin{align*}
		f_2&=\frac{M^2 r}{\Delta ^2}-\frac{M}{\Delta }-\frac{2 M r^2}{\Delta ^2}+\frac{r^3}{\Delta ^2},\\
		f_1&=2 M r^2-2 r^3,\\
		f_0&=\Delta ^2 r^3.
	\end{align*}
Substituting \Cref{kc} into \Cref{circondition3} yields another quadratic equation in $x$,	
		\begin{equation}\label{function1}
		F(x)=d_2 x^2+d_1 x+ d_0=0,
	\end{equation}	
	where
	\begin{align*}
		d_2 &=a^2 e_1^2 \cos ^2\xi -2 a^2 e_1^2-6 e_1^2 r^2+l_1^2 \sec ^2\xi ,\\
		\begin{split}
				d_1 &=2 a^2 e_0 \cdot e_1 \cos ^2\xi -4 a^2 e_0 \cdot e_1+a^2 \sin ^2\xi +a^2\\
				&-12 e_0 \cdot e_1 r^2+2 l_0 \cdot l_1 \sec ^2\xi -6 M r+6 r^2,
		\end{split}\\
		d_0&=a^2 e_0^2 \cos ^2\xi -2 a^2 e_0^2-6 e_0^2 r^2+l_0^2 \sec ^2\xi .
	\end{align*}
	\Cref{fF_x} illustrates the roots of these two quadratic functions for representative parameters. Although their coefficients vary with the parameters, the two functions always share a common root, which encodes the relation between $a$ and $r_t$. 
With the Vieta's formulas, we can obtain
		\begin{eqnarray}\label{f-for-a-r}
\left(\frac{2f_{2}(f_{2}\cdot d_{0}-d_{2}\cdot f_{0})}{d_{2}\cdot f_{1}-f_{2}\cdot d_{1}}+f_{1}\right)^2-(f_{1}^{2}-4f_{2}\cdot f_{0})=0.\nonumber\\
		\end{eqnarray}
This equation yields a polynomial equation in $a^2\equiv\eta$:
			\begin{equation}\label{function2}
	P_{6}\eta^6+P_{5}\eta^5+P_{4}\eta^4+P_{3}\eta^3+P_{2}\eta^2+P_{1}\eta+P_{0}=0,
	\end{equation}	
	where
		\begin{widetext}
	\begin{align*}
		P_{0}&=128 r^{10} (r-6 M)^2 ,\\
	    P_{1}&=256 r^8 \left(3 \left(4 M^2-r^2\right) \cos 2 \xi -2 M (6 M+7 r)\right),\\
		P_{2}&=32 r^6 \left(-4 \left(44 M^2-12 M r+3 r^2\right) \cos 2 \xi +\left(44 M^2-60 M r+15 r^2\right) \cos 4 \xi +132 M^2+12 M r+33 r^2\right),\\
		P_{3}&=-64 r^4 \sin ^2\xi  \left(-8 \left(6 M^2+3 M r-7 r^2\right) \cos 2 \xi +3 \left(4 M^2-8 M r+3 r^2\right) \cos 4 \xi +36 M^2+48 M r+7 r^2\right),\\
		P_{4}&=16 r^2 \sin ^4\xi \left(\left(-144 M^2+112 M r+60 r^2\right) \cos 2 \xi +\left(36 M^2-28 M r+9 r^2\right) \cos 4 \xi +3 \left(36 M^2-28 M r+57 r^2\right)\right),\\
		P_{5}&=384 r \sin ^6\xi  ((2 M+r) \cos 2 \xi -2 M+3 r),\\
		P_{6}&=128 \sin ^8\xi. 
	\end{align*}
	\end{widetext}	
	We define $q:=6M-r,\eta_{1}:=\eta\sin ^2\xi,\eta_{2}:=\eta\cos ^2\xi$ and rewrite \Cref{function2} as:	
		\begin{widetext}
		\begin{align}
			\begin{split}
				\left(\eta_{2} \left(\eta_{1}^2+6 \eta_{1} r^2-3 r^4\right)+\frac{1}{3} \left(3 \eta_{1}^3-3 \eta_{1}^2 r (q-2 r)+\eta_{1} r^3 (2 q+11 r)-3 q r^5\right)+4 \sqrt{\frac{2}{3}} \sqrt{\eta_{2} \left(r^3-\eta_{1} r\right)^3 (q+r)}\right)\times\\
				\left(\eta_{2} \left(\eta_{1}^2+6 \eta_{1} r^2-3 r^4\right)+\frac{1}{3} \left(3 \eta_{1}^3-3 \eta_{1}^2 r (q-2 r)+\eta_{1} r^3 (2 q+11 r)-3 q r^5\right)-4 \sqrt{\frac{2}{3}} \sqrt{\eta_{2} \left(r^3-\eta_{1} r\right)^3 (q+r)}\right)=0,
			\end{split}
		\end{align}
	\end{widetext}
where the first factor corresponds to the $a>0$ case and the second factor corresponds to the $a<0$ case. For physically sensible parameters, $P_{3}$ through $P_{6}$ are much smaller than the remaining coefficients, as shown in \Cref{A0-6}. 
Neglecting the higher-order terms yields the following quadratic equation	
\begin{equation}\label{f-itsco-a2-r}
	P_{2}\eta^2+P_{1}\eta+P_{0}=0,
\end{equation}
whose solutions are
	\begin{equation}
\eta_t^\pm(r,\xi,M)=\frac{P_{1}\pm \sqrt{D_t(r,\xi,M)}}{-2P_{2}},
\end{equation}
where $D_t(r,\xi,M)=P_{1}^{2}-4P_{2}P_{0}$. A discussion about these two solutions is given below.

\begin{figure}[thb]
	\includegraphics[scale=0.8]{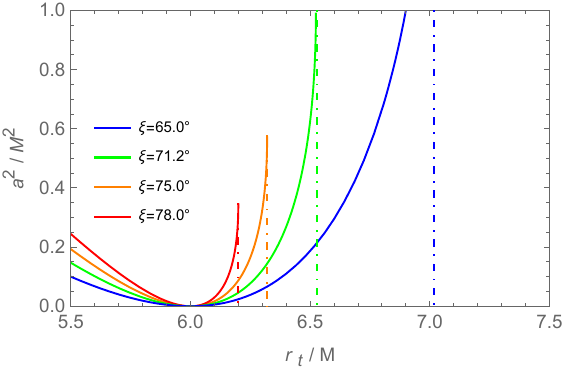}
	\caption{Spin related parameter $\eta_t^+$ vs. TISCO radius $r_t$ for different tilt angles $\xi=65^\circ$, $71.2^\circ$, $75^\circ$, and $78^\circ$.  $\xi=71.2^\circ$ is the critical case. The dot-dashed lines represent the boundary values $r_t^R$. }
	\label{boundary}
\end{figure}

\begin{figure}[hbt]
	\includegraphics[scale=0.9]{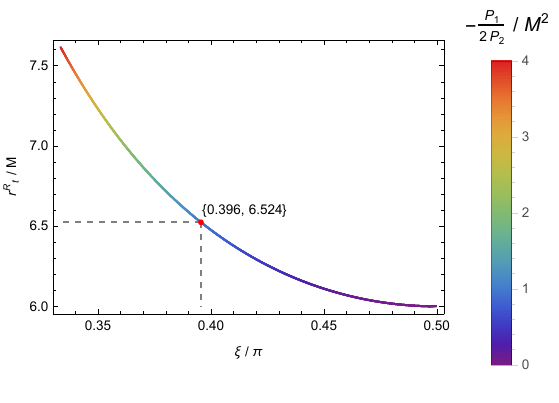}
	\caption{ Curve of boundary value $r_t^R$ vs. tilt angle $\xi$. The color indicates value of $\eta_t^+(r_t^R)$ along the curve. The red dot marks the critical value corresponding to $\eta_t^+(r_t^R)=\frac{-P_{1}}{2P_{2}}/M^2=1$.}
	\label{critical}
\end{figure}

It is found that the branch $\eta_t^-(r,\xi,M)$ exists only when the tilt angle $\xi$ exceeds a threshold $\xi_{0}$. The radical in the solutions requires $D_t(r,\xi,M)\geq 0$, and the black hole condition requires $\eta_t^\pm \leq M^{2}$. The former condition holds on an interval $[r_t^L,r_t^R]$, whose endpoints satisfy $D_t(r_t^L,\xi,M)=D_t(r_t^R,\xi,M)=0$; the latter holds on the intervals $[r_t^{+\min},r_t^{+\max}]$, and also on $[r_t^{-\min},r_t^{-\max}]$ when $\xi>\xi_{0}$. For small tilt angles, we have  $r_t^L<r_t^{+\min}<r_t^{+\max}<r_t^R$. As $\xi$ increases, $r_t^R$ approaches $r_t^{+\max}$ and the two coincide for $\xi\geq\xi_{0}$, as shown in \Cref{boundary}. 
When $\xi>\xi_{0}$, we have $\eta_t^+(r_t^R)<M^{2}$, and $\eta_t^-(r,\xi,M)$ appears with a maximum value $M^{2}$. 
In \Cref{critical}, the relation between $r_t^R$ and $\xi$ is shown as a curve, with the color of each point encoding the value of $\eta_t^+(r_t^R,\xi,M)$; the red dot marks the critical value $\xi_{0}=71.2^{\circ}$, in agreement with the result in Ref. \cite{al2024tilted}.  

As we mentioned before, positive and negative values of $a$ correspond to prograde and retrograde motion, respectively. We find that $a=-\sqrt{\eta_t^-}$ because \Cref{circondition1,circondition2,circondition3} is not satisfied by $a=\sqrt{\eta_t^-}$.
The solutions for $a$ are summarized as following:

\begin{itemize}
  \item $\xi\leq\xi_{0}$
  \begin{equation}\label{IT1}
	a=\begin{cases}	
		\sqrt{\eta_t^+(r_t,\xi,M)}&r_t^{+\min} \leq r_t \leq 6 M \\
		-\sqrt{\eta_t^+(r_t,\xi,M)}& 6 M\mathrm{<} r_t \leq r_t^{+\max} 
	\end{cases}
\end{equation}
  
  \item $\xi\mathrm{>}\xi_{0}$
  \begin{equation}\label{IT2}
	a=\begin{cases}	
		\sqrt{\eta_t^+(r_t,\xi,M)}&r_t^{+\min} \leq r_t \leq 6M \\
		-\sqrt{\eta_t^+(r_t,\xi,M)}& 6M\mathrm{<} r_t \leq r_t^R \\
		-\sqrt{\eta_t^-(r_t,\xi,M)}& r_t^{-\min}\leq r_t \mathrm{<} r_t^R
	\end{cases}
\end{equation}
\end{itemize}

We now discuss two special cases. First, for motions in the equatorial plane ($\xi=0$), we have $P_{6}=P_{5}=P_{4}=P_{3}=0$, and \Cref{function2} reduces to the exact solution
\begin{equation}\label{sol}
	a=\begin{cases}	
		\sqrt{	\frac{1}{9} \left(-8 \sqrt{3 M r^3-2 M^2 r^2}+14 M r+3 r^2\right)}&r \leq 6M \\
		-\sqrt{	\frac{1}{9} \left(-8 \sqrt{3 M r^3-2 M^2 r^2}+14 M r+3 r^2\right)}& r > 6M .
	\end{cases}
\end{equation}

\begin{figure}[hbt]
	\includegraphics[scale=0.8]{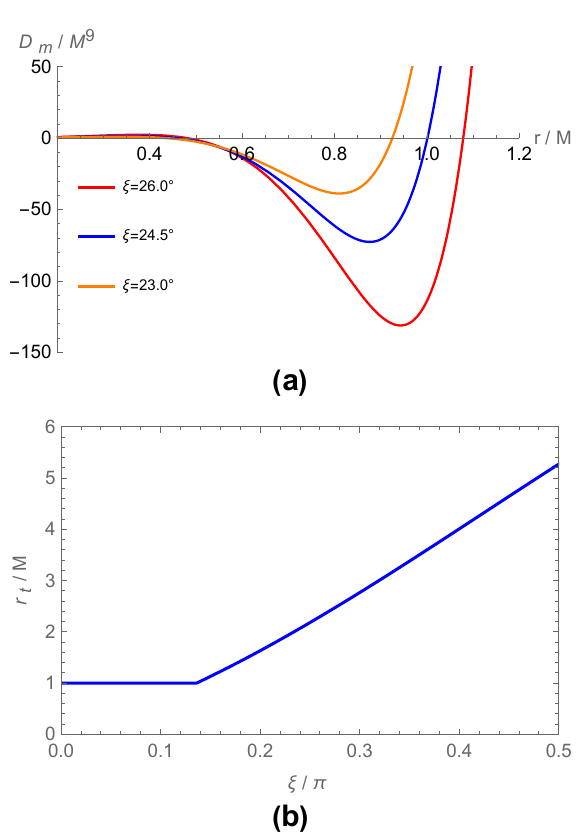}
	\caption{Prograde TISCOs around an extreme Kerr black hole ($a=M$). (a): Zeroes of $D_m$ near $r=M$ for different tilt angles of $26^\circ$, $24.5^\circ$, and $23^\circ$. (b): Prograde TISCO radius $r_t$ vs. tilt angle $\xi$.}
	\label{limit}
\end{figure}
Second, for the limiting case $a^2=M^2$, \Cref{function2} can be rewritten as $(M-r)^3 D_m(r,\xi,M)=0$, where the explicit form of the polynomial $D_m(r,\xi,M)$ is not shown here. 
It is found that $D_m=0$ admits three non-zero real solutions for $r$ for a given tilt angle. The largest one lies outside the event horizon and is the radius of the retrograde ITSCO, while the smallest lies inside the event horizon. 
The middle solution yields the radius of the prograde ITSCO, and it is greater than $M$ (i.e., outside the event horizon) when the tilt angle exceeds a critical value $\xi_{*}$, which is illustrated in \Cref{limit}(a).
 The critical value $\xi_{*}$ is determined by $D_m(r=M,\xi_{*})=0$ and is approximately $24.5^\circ$, implying that the tilted stable spherical orbits can approach arbitrarily close to the event horizon for small tilt angles.  
 In \Cref{limit}(b), we shows a curve illustrating the relation between the radius of the prograde ITSCO $r_t$ and the tilt angle $\xi$, obtained by solving  $D_m(r,\xi,M)=0$ numerically; the relation becomes approximately linear once $\xi$ exceeds the critical value. 
 
A particle on unstable tilted spherical orbit with a radius smaller than $r_t$ has more energy than that on ITSCO. The innermost limiting orbit is the so-called LCO which is in fact a spherical photon orbit. 
In the next, we will consider the equation satisfied by the radius $r_l$ of LCO, and provide a proof for that it is a spherical photon orbit.
The radius $r_l$ of LCO can be determined by $\mathcal{E}^{-1}=0$. Solving this equation directly is complicated, however, it is found that solving $c_2=0$ instead yields the same result. 
Then $c_2=0$ yields:
\begin{equation}\label{function3}
	B_{2}\eta^2+B_{1}\eta+B_{0}=0,
\end{equation}
where
\begin{align*}
	B_{2}&=(M+r)^2 \tan ^2 \xi -(M-r)^2 \sin ^2\xi ,\\
	B_{1}&=2 r^2 \left(\left(r^2-3 M^2\right) \tan ^2\xi-2 M r \sec ^2\xi \right),\\
	B_{0}&=r^4 (r-3 M)^2 \sec ^2\xi.
\end{align*}

The energy and angular momentum of photons on a photon sphere satisfy the following relationship \cite{tavlayan2020exact}
\begin{align}
	\frac{\mathcal{L}_{\gamma}}{\mathcal{E}_{\gamma}}&=-\frac{r^{3}-3Mr^{2}+a^{2}r+a^{2}M}{a(r-M)},\notag\\
	\frac{Q_{\gamma}}{\mathcal{E}_{\gamma}^{2}}&=-\frac{r^{3}(r^{3}-6Mr^{2}+9M^{2}r-4a^{2}M)}{a^{2}(r-M)^{2}}.
	\label{condition-ph}
\end{align}
Here $Q_{\gamma}=\mathcal{K}_{\gamma}-(\mathcal{L}_{\gamma}-a \mathcal{E}_{\gamma})^2$ is another expression of the Carter constant. 
The relation between the  Carter constant $\mathcal{K}_{\gamma}$ and the tilt angle $\xi$ is
\begin{equation}\label{kph}
	\mathcal{K}_{\gamma}=\left(a\mathcal{E}_{\gamma}\cos\xi-\frac{\mathcal{L}_{\gamma}}{\cos\xi}\right)^2.
\end{equation}
Combining \Cref{condition-ph,kph}, we can obtain \Cref{function3}, which proves that the LCO is a spherical photon orbit.

The roots in $\eta$ of \Cref{function3} are
\begin{align}
	\begin{split}
		\begin{cases}
			\eta_l^+(r,\xi,M)=\frac{r^2 \left(-3 M^2-2 M r+r^2\right) \csc ^2\xi}{(M-r)^2 \cos ^2\xi -(M+r)^2 }\\[5pt]+\frac{\cot ^2\xi  \left(\sqrt{D_l(r,\xi,M)} \sqrt{2 M r^5 \sec ^2\xi }+3 M^2 r^2-r^4\right)}{(M-r)^2 \cos ^2\xi -(M+r)^2},
				\\[20pt]
			\eta_l^-(r,\xi,M)=\frac{r^2 \left(-3 M^2-2 M r+r^2\right) \csc ^2\xi}{(M-r)^2 \cos ^2\xi -(M+r)^2 }\\[5pt]-\frac{\cot ^2\xi  \left(\sqrt{D_l(r,\xi,M)} \sqrt{2 M r^5 \sec ^2\xi }-3 M^2 r^2+r^4\right)}{(M-r)^2 \cos ^2\xi -(M+r)^2},
		\end{cases}
	\end{split}
\end{align}
where
\begin{align}
	\begin{split}
		D_l(r,\xi,M)&=\left(6 M^2-7 M r+2 r^2\right) \cos 2 \xi \\
		&-6 M^2+9 M r-2 r^2.
	\end{split}
\end{align}
The condition $D_l\geq 0$ holds on the interval $[r_l^L,r_l^R]$, where
 \begin{align}
 	\begin{split}
 		\begin{cases}
 		r_l^R&=\frac{1}{16} \csc ^2\xi \sqrt{2 M^2 (-60 \cos 2 \xi +\cos 4 \xi +67)}\\&-\frac{1}{16} \csc ^2\xi \left(14 M \cos 2 \xi +18 M\right),
 			\\[10pt]
 			r_l^L&=-\frac{1}{16} \csc ^2\xi \sqrt{2 M^2 (-60 \cos 2 \xi +\cos 4 \xi +67)}\\&-\frac{1}{16} \csc ^2\xi \left(14 M \cos 2 \xi +18 M\right).
 		\end{cases}
 	\end{split}
 \end{align}
The branches $\eta_l^\pm$ holds on the intervals $[r_l^{+\min},r_l^{+\max}]$ and $[r_l^{-\min},r_l^{-\max}]$, respectively. 
Above a critical value $\xi_1$, we have $r_l^{+\max}=r_l^R$. The critical value $\xi_1$ is approximately $56.5^\circ$, which can be obtained from $\eta_l^+(r_l^R,\xi_{1},M)=0$.
The solutions for $a$ are summarized as following:
\begin{itemize}
  \item $\xi\leq\xi_{1}$
   \begin{equation}\label{LC1}
 	a=\begin{cases}	
 		\sqrt{\eta_l^+(r,\xi,M)}&r_l^{+\min} \leq r_l \leq 3 M \\
 		-\sqrt{\eta_l^+(r,\xi,M)}& 3 M\mathrm{<} r_l \leq r_l^{+\max}
 	\end{cases}
 \end{equation}
  \item $\xi\mathrm{>}\xi_{1}$
   \begin{equation}\label{LC2}
 	a=\begin{cases}	
 		\sqrt{\eta_l^+(r,\xi,M)}&r_l^{+\min} \leq r_l \leq 3 M \\
 		-\sqrt{\eta_l^+(r,\xi,M)}& 3 M\mathrm{<} r_l \leq r_l^R \\
 		-\sqrt{\eta_l^-(r,\xi,M)}& r_l^{-\min}\leq r_l \mathrm{<} r_l^R
 	\end{cases}
 \end{equation}
\end{itemize}

 	\begin{figure*}[hbt]
 	\includegraphics[scale=0.8]{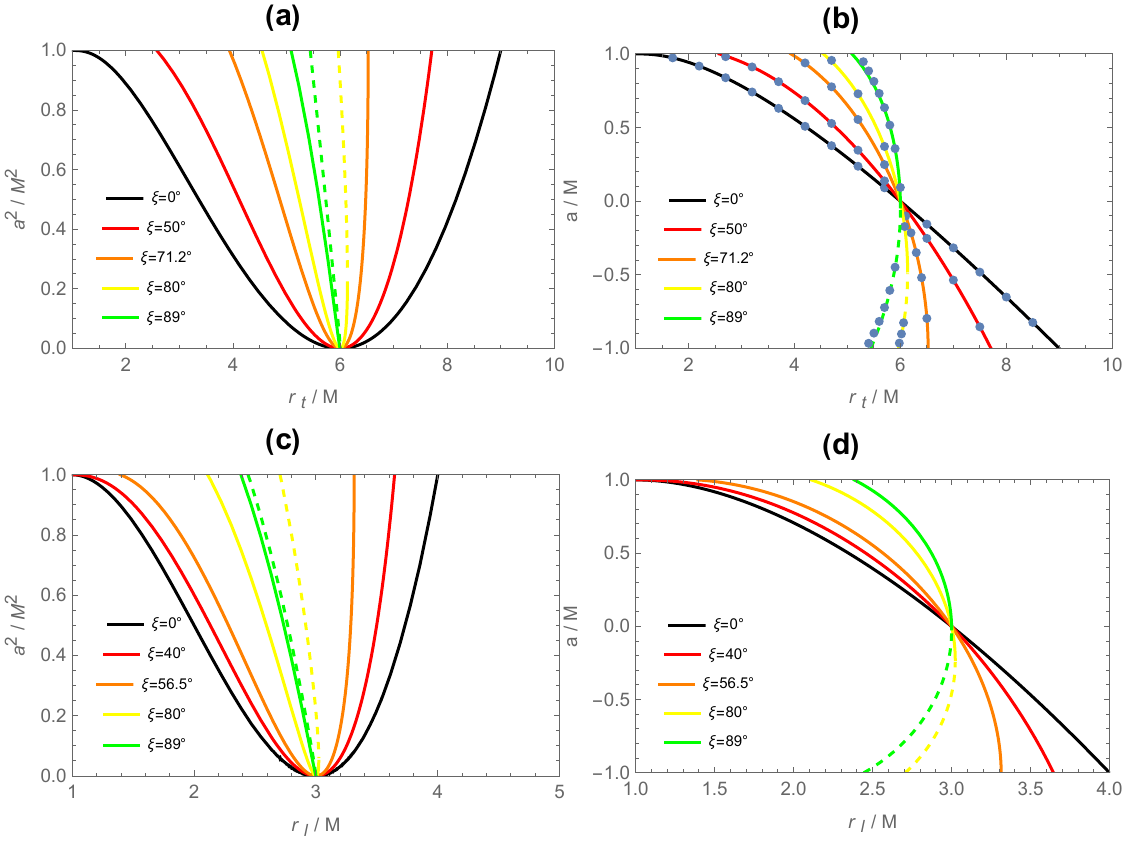}
 	\caption{Dependence of the radii of TISCOs and LCOs on spin parameter for different tilt angles. (a) $\eta_t^\pm(r_t,\xi,M)$ vs. $r_t$ ; (b) Plots of \Cref{IT1,IT2}; (c) $\eta_l^\pm(r_l,\xi,M)$ vs. $r_l$; (d) Plots of \Cref{LC1,LC2}. Solid lines correspond to the $``+"$ solutions and dashed lines to the $``-"$ solutions. Blue dots represent typical numerical results.}
 	\label{a-risco-rlast}
 \end{figure*}	
To this point in this subsection, we have provided approximate analytic expressions for the ITSCOs in \Cref{IT1,IT2}, and exact analytic formulas for LCOs in \Cref{LC1,LC2}.
In \Cref{a-risco-rlast}, we present numerical illustration of the analytic expressions for the ITSCOs and LCOs, where the relations between spin parameter $a$ and orbit radii 
$r_t$ or $r_l$ are plotted for several typical values of tilt angle $\xi$.

The curves with $\xi=0^\circ$ in \Cref{a-risco-rlast}(a) and (c) correspond to the equatorial ITSCOs and LCOs, respectively. In (a), we can see the typical ISCO radii: $r_t=6M$ for $a=0$, and $r_t=9M$ (retrograde) and $r_t=1M$ (prograde) for $a=1$. In (c), we can see the typical photon sphere radii: $r_l=3M$ for $a=0$, and $r_l=4M$ (retrograde) and $r_l=1M$ (prograde) for $a=1$. As the tilt angle increases, the radii of prograde and retrograde ISCOs/LCOs converge toward each other.
In (a), each value of $a^2$ corresponds to two values of $r_t$: the smaller is the radius of the prograde orbit, and the larger is that of the retrograde orbit.
Further, when the tilt angle below the critical value ($71.2^\circ$), the two radii are both determined by $\eta_t^+$; when the tilt angle above the critical value, the radius of the prograde orbit is determined by $\eta_t^+$ while the radius of the retrograde orbit is determined by $\eta_t^+$ (for small $a$) and $\eta_t^-$ (for large $a$). This can be seen more clearly in \Cref{a-risco-rlast}(b). The two branches of solutions for the retrograde ITSCOs breaks the one-to-one correspondence between $a$ and $r$.
An analogous situation holds for the LCOs. From \Cref{a-risco-rlast}(b), we can also see that although \Cref{IT1,IT2} are approximate analytic expressions for the ITSCOs, they 
agree well with the exact numerical results (denoted by the dots). Noticeable deviations appear only when the tilt angle approaches $\frac{\pi}{2}$. For large tilt angles, $P_{6}$ and $P_{5}$ can still be safely neglected, reducing \Cref{function2} to a fourth-order polynomial equation which has more accurate but considerably more complex approximate expressions than \Cref{IT1,IT2}.  \Cref{a-risco-rlast}(b) and (d) are consistent with the results in Ref.\cite{al2024tilted}.

\section{Analytical formulas for the precession frequencies}

In Ref.\cite{al2024tilted}, it was found that although a tilt circular orbit around a Kerr black hole looks complicated, a simple transformation 
 $\phi(\tau)\rightarrow\phi(\tau)-\omega_p \tau$ makes the orbit fixed and perfectly circular. Here $\omega_p$ is the precession angular
speed of the tilt circular orbit, and surprisingly, $\omega_p$ is constant over the orbit.

\begin{figure}[thb]
		\includegraphics[scale=0.7]{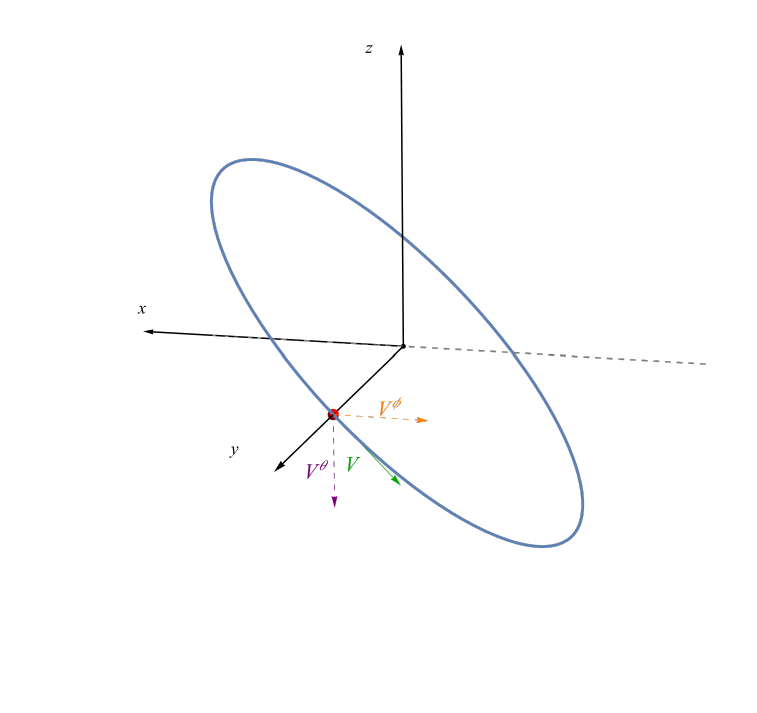}
		\caption{A diagram illustrating the tangent vector of a circle and its decomposition. The red dot marks one  intersection point between the circle and the equatorial plane. Its polar and azimuthal coordinates are $\phi=\theta=\frac{\pi}{2}$.}
		\label{illu}
	\end{figure}

In this section, we perform a detailed analysis on the analytic approximate expression for the precession frequency $\omega_p$.  
We transform the spatial BL coordinates $(r,\theta,\phi)$ to Cartesian coordinates $(x,y,z)$ with the following mapping
\begin{align}&x=r\cos\phi\sin\theta,\\&y=r\sin\phi\sin\theta,\\&z=r\cos\theta.\end{align}
Compared with the standard oblate spheroidal coordinates, this coordinate system facilitates the subsequent geometric analysis. 
In the Cartesian coordinate system $(x,y,z)$, a circle centered at the origin and inclined at an angle $\xi$ to the equatorial plane satisfies
	\begin{equation}\label{circular-condition}
		\cot\theta=\cos\phi\tan \xi.
	\end{equation}
We illustrate this inclined circle in \Cref{illu}. The red dot marks the intersection point of the circle and the equatorial plane with $\theta=\frac{\pi}{2}$ and $\phi=\frac{\pi}{2}$.
The tangent vector there is $\mathbf{V}=\tan \xi\,\partial_\theta+\partial_\phi$ with $\frac{d\phi}{dl}=1$ for convenience.  

For a given time $t_0$, the induced metric for the three-dimensional hypersurface of the Kerr spacetime is
	\begin{align}
		\begin{split}
			&dl^{2}=\gamma_{ij}dx^idx^j=\frac{\Sigma}{\Delta}dr^2+\Sigma d\theta^2\\
			&+\left(r^2+a^2+\frac{2Mra^2\sin^2\theta}{\Sigma}\right)\sin^2\theta d\phi^2.
		\end{split}
	\end{align}
In this hypersurface, the tangent of the angle $\beta$ between the tangent vector $\mathbf{V}$ and the equatorial plane is
	\begin{equation}\label{anglefunction}
		\tan\beta=\frac{\sqrt{\gamma_{\theta\theta}(\mathbf{V}^\theta)^2}}{	\sqrt{\gamma_{\phi\phi}(\mathbf{V}^\phi)^2}}=\frac{\tan \xi}{\sqrt{1+\frac{a^2}{r^2}\left(1+\frac{2M}{r}\right)}}.
	\end{equation}
When $a=0$, $\beta=\xi$, which is consistent with the result in Schwarzschild spacetime. 

In the hypersurface, consider a particle moving on a tilted orbit with tilt angle $\xi$. The spatial coordinates of the particle are $(r,\theta(\tau),\phi(\tau))$, where $\tau$ is the proper time of the particle. We shift the azimuthal angle of the particle as follows
	\begin{equation}\label{tra}
	\phi(\tau)\to\phi(\tau)-\omega_p\tau.
\end{equation}
Suppose that the orbit becomes circular after this shift. Then, at the red dot, the three-dimensional velocity of the shifted particle, $V=(0,\dot{\theta},\dot{\phi}-\omega_p)$, should be parallel to $\mathbf{V}$, which yields
	\begin{equation}
		\frac{\sqrt{\gamma_{\theta\theta}(-\dot{\theta})^2}}{	\sqrt{\gamma_{\phi\phi}(\dot{\phi}-\omega_p)^2}}=\frac{\tan \xi}{\sqrt{1+\frac{a^2}{r^2}\left(1+\frac{2M}{r}\right)}}.
	\end{equation}
Then, we obtain the following approximate precession frequency for $\omega_p$	
	\begin{align}
		\begin{split}
			\omega_p^u(r,\xi,M)&=-\sqrt{\frac{\left(\mathcal{K}-(\mathcal{L}-a \mathcal{E} )^2\right)\cot ^2\xi}{r^4}}\\
			&+\frac{2 a M \mathcal{E} -2 \mathcal{L} M+\mathcal{L} r}{a^2 r-2 M r^2+r^3},
		\end{split}\label{frequency}
	\end{align}
which is more accurate than the similar result in Ref. \cite{al2024tilted}.

In fact, the precession frequency of a tilted orbit can also be numerically calculated exactly. From the polar equation of motion \Cref{Vtheta}, the polar oscillation period is
	\begin{align}
		\begin{split}
			T_{\theta}=2\int_{\frac{\pi}{2}- \xi}^{\frac{\pi}{2}+ \xi}\frac{\Sigma}{\sqrt{-a^2 \cos ^2\theta -\left(a \mathcal{E}  \sin \theta -\frac{\mathcal{L}}{\sin \theta }\right)^2+\mathcal{K}}}d\theta.
		\end{split}\label{nuperiod}
	\end{align}
Then, the precession frequency is	
	\begin{equation}\label{nufrequency}
		\omega_p=\frac{\int_{0}^{T_{\theta}}\dot{\phi}d\tau-2\pi}{T_{\theta}}.
	\end{equation}

\begin{figure*}[htb]
		\centering
		\subfigure[]{
			\begin{minipage}[t]{0.4\textwidth}
				\centering
				\includegraphics[scale=0.9]{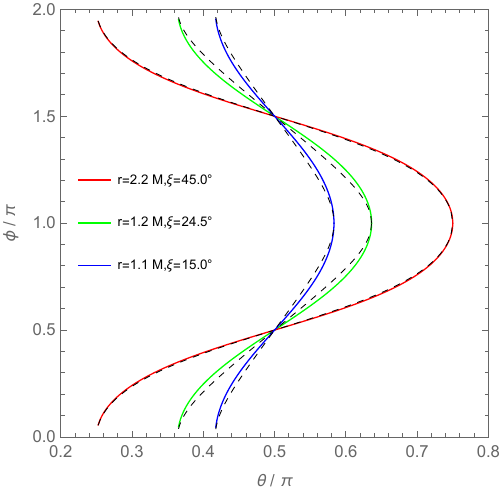}
			\end{minipage}
		}
		\hfill
		\centering
		\subfigure[]{
			\begin{minipage}[t]{0.4\textwidth}
				\centering
				\includegraphics[scale=0.9]{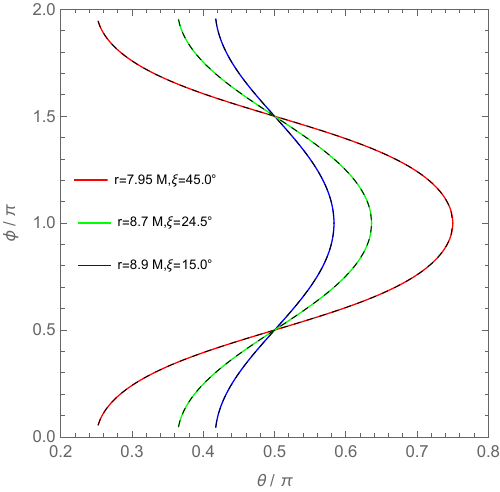}
			\end{minipage}
		}
		\hfill
		\caption{Curves of $\phi$ vs. $\theta$ for prograde (Left) and retrograde (Right) TISCO orbits in extreme Kerr black hole.  Black dashed line represents the numerical curves after applying the shift in \Cref{tra} with $\omega_p=\omega_p^u$. Solid lines correspond to the curves of a standard circle.}
		\label{th-ph}
	\end{figure*}

It is found that the approximate formula for the precession frequency in \Cref{frequency} agrees well with the numerical results except for prograde orbits in nearly extreme cases ($a\sim M$ and $r\sim r_t$). And, the deviation from the numerical results grows as $a\to M$ for prograde orbits while is negligible for retrograde orbits.  We show the curves of $\phi$ vs. $\theta$ for different model parameters with $a^2=M^2$ in \Cref{th-ph}, and compare the approximate results with the exact numerical results.  
As $a\to M$, the prograde orbit becomes a distorted circle whose polar angle $\theta$ and azimuthal angle $\phi$ no longer strictly satisfy \Cref{circular-condition}. 
A qualitative explanation for these results is that prograde orbits lie closer to the black hole and are therefore more distorted by the frame-dragging effect than the retrograde orbits.

\begin{figure*}[htb]
		\centering
		\subfigure[]{
			\begin{minipage}[t]{0.45\textwidth}
				\centering
				\includegraphics[scale=0.9]{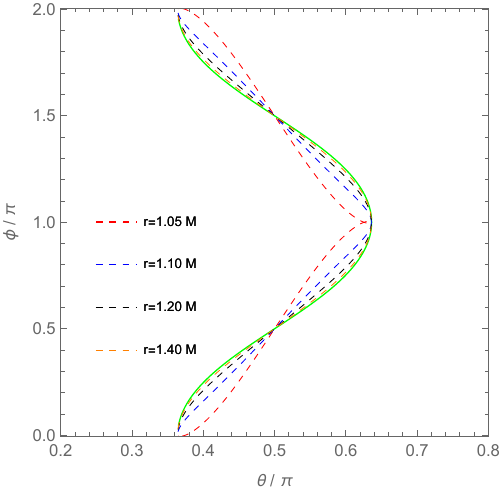}
			\end{minipage}
		}
		\hfill
		\centering
		\subfigure[]{
			\begin{minipage}[t]{0.45\textwidth}
				\centering
				\includegraphics[scale=0.7]{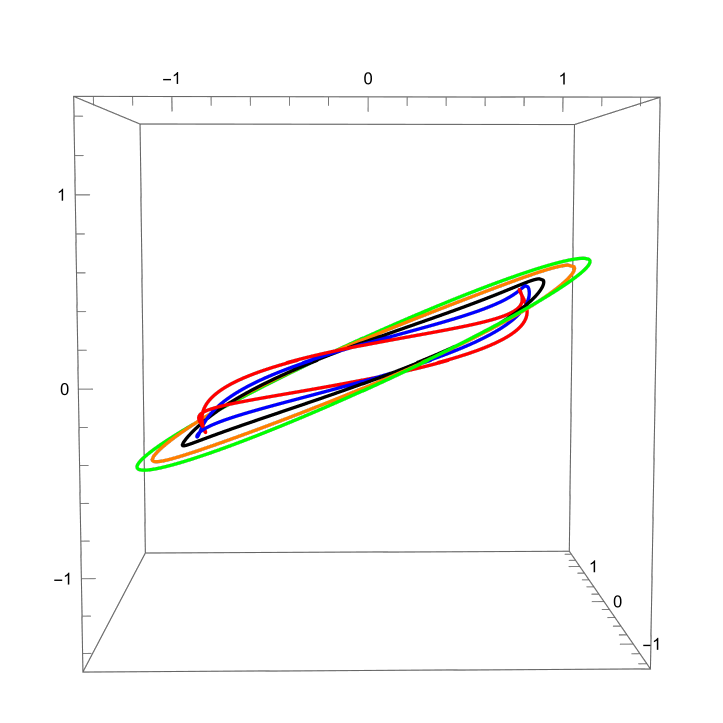}
			\end{minipage}
		}
		\hfill
		\caption{Prograde orbits with critical tilt angle $\xi_{*}$ around an extreme Kerr black hole ($a=M$). Left panel shows curves of $\phi$ vs. $\theta$ for orbits near the event horizon; solid green line shows the curve of a standard circle; dashed lines represents the numerical curves with $\omega_p=\omega_p^u$. Right panel shows the closed orbits in the Cartesian coordinate system. Colors are consistent across the panels.}
		\label{w-phth-3d}
	\end{figure*}

The distortion effect is particularly pronounced in an extreme Kerr black hole case with $a=M$. For the critical angle $\xi_{*}$, where particles can approach the event horizon, \Cref{w-phth-3d} shows a strong distortion for orbits close to the event horizon (e.g. the case $r=1.05M$). 
The key reason is that \Cref{circular-condition} cannot account for the relation between polar angle $\theta$ and azimuthal angle $\phi$ in all situations: the value of $\beta$ calculated from \Cref{anglefunction} is greater than the actual value. 

\begin{figure}[htb]
		\includegraphics[scale=0.65]{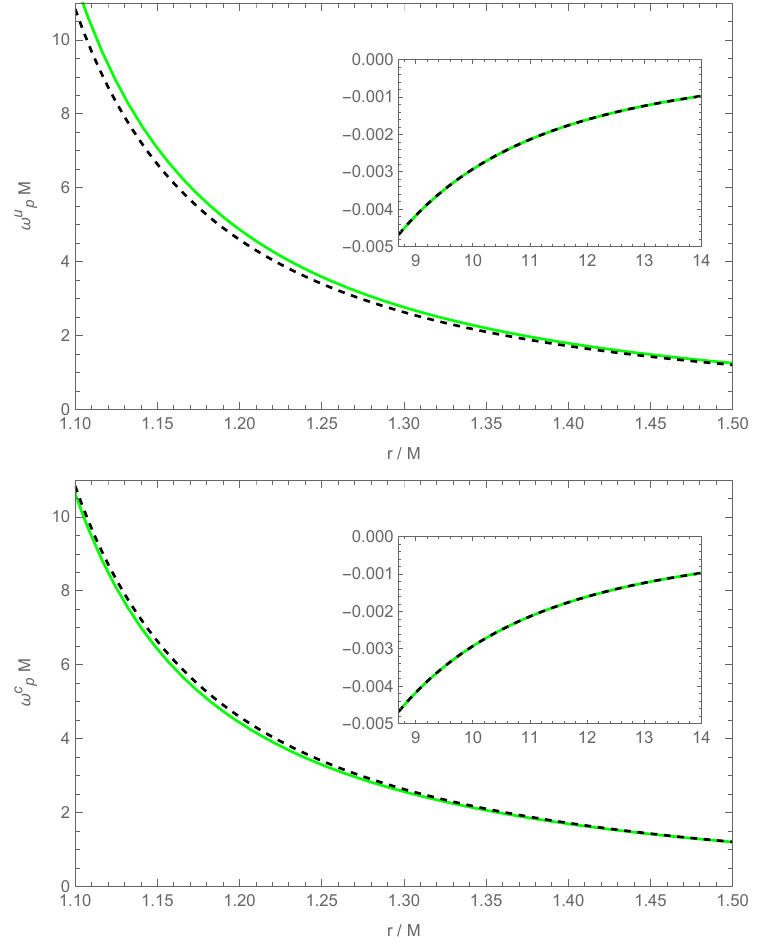}
		\hfill
		\caption{Plots of the approximate precession frequencies $\omega_p^u$ and $\omega_p^c$ for orbits with a tilt angle of $\xi = 24.5^{\circ}$ around an extreme Kerr black hole ($a^2 = M^2$). Solid lines: $\omega_p^u$ (top panel) and $\omega_p^c$ (bottom panel). Black dashed lines show the exact numerical results for comparison. The inset panels show the retrograde cases.}
		\label{newold-w-r-xi0}
	\end{figure}

\begin{figure*}[thb]
		\includegraphics[scale=0.8]{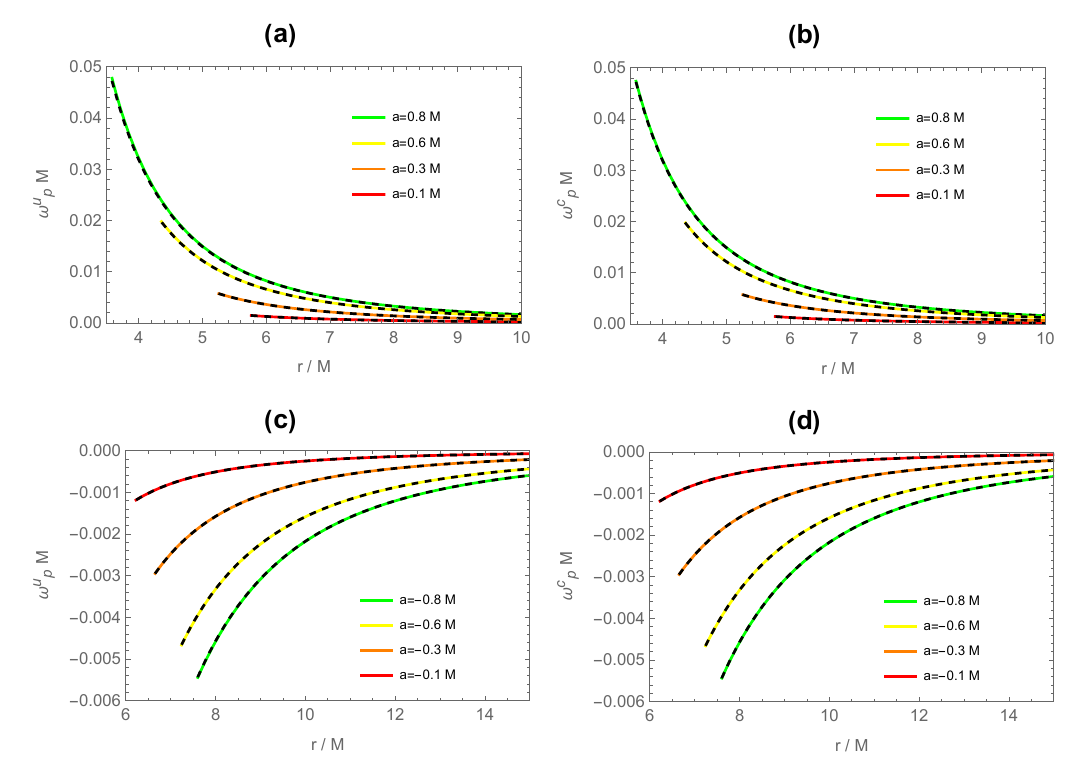}
		\caption{Plots of the two approximate expressions $\omega_p^u$ and $\omega_p^c$ with tilt angle $\xi=45^\circ$ for various other model parameters. Black dashed lines represent the exact numerical results.}
		\label{w1}
	\end{figure*}

\begin{figure*}[thb]
		\includegraphics[scale=0.75]{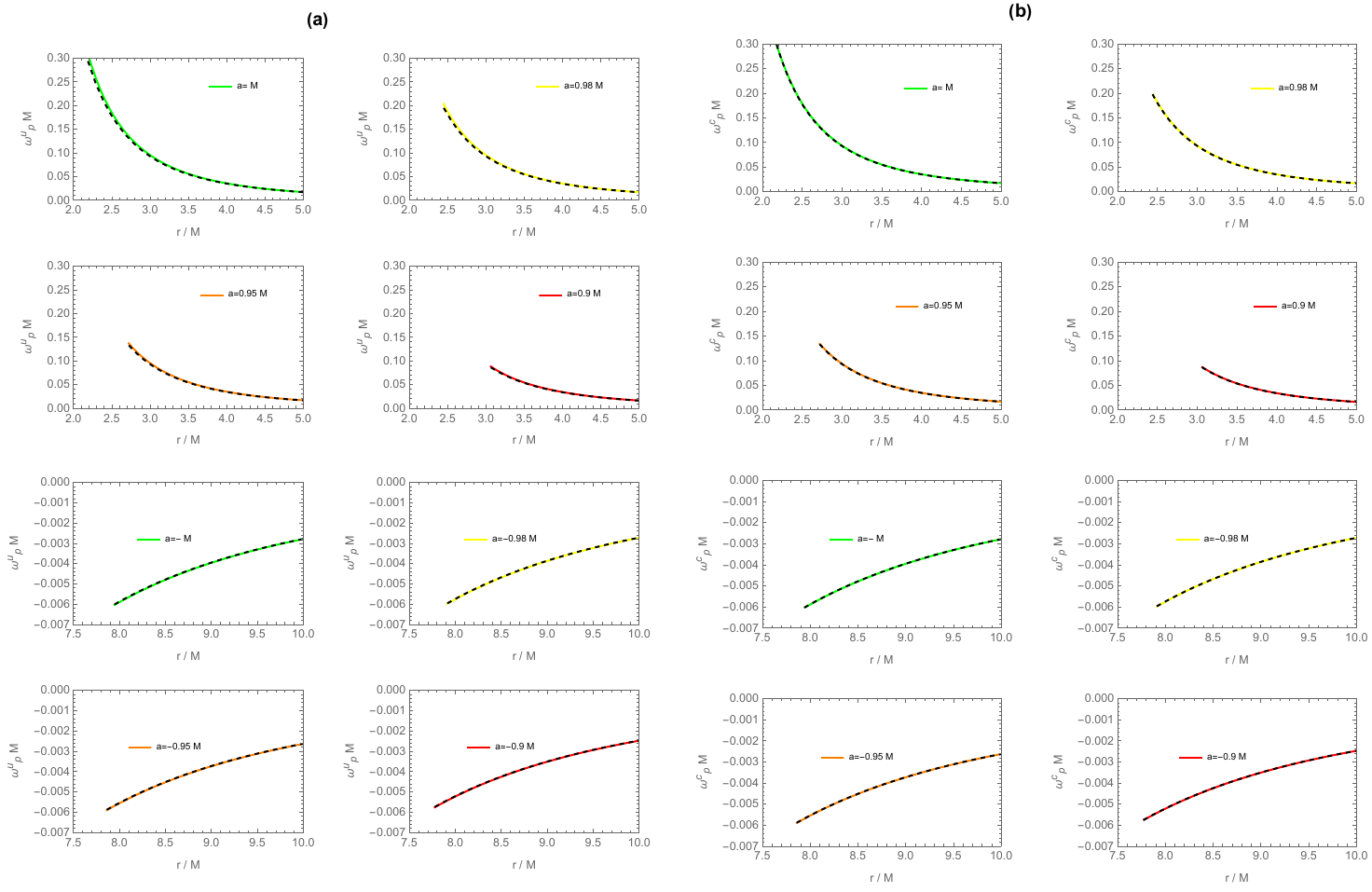}
		\caption{Plots of the two approximate expressions $\omega_p^u$ and $\omega_p^c$ with tilt angle $\xi=45^\circ$ for orbits under extreme conditions where $ |a| \geq 0.9 M$. Black dashed lines represent the exact numerical results.}
		\label{w}
	\end{figure*}

Here we propose a correction function $C_{\phi}$ to modify \Cref{anglefunction}, and the corrected angular relation is determined by
	\begin{align}
		\tan\beta=\frac{\tan \xi}{\sqrt{1+\frac{a^2}{r^2}\left(1+\frac{2M}{r}\right)}\cdot C_{\phi}},
	\end{align}
	where
	\begin{align*}
		C_{\phi}=\sqrt{1+\frac{a^3 \left(\frac{(2M)^7}{r^7}+\frac{(2M)^5}{r^5}+\frac{ (2M)^3}{r^3}+\frac{2 M}{r}+1\right) \sin ^4\xi }{r^3}}.
	\end{align*}
The effect of $C_{\phi}$ becomes significant only near the black-hole center, and the corrected precession frequency is given by
	\begin{align}
		\begin{split}
			\omega_p^c(r,\xi,M)&=-\sqrt{\frac{\left(\mathcal{K}-(\mathcal{L}-a \mathcal{E} )^2\right)\cot ^2\xi}{r^4}C_{\phi}^{2}}\\
			&+\frac{2 a M \mathcal{E} -2 \mathcal{L} M+\mathcal{L} r}{a^2 r-2 M r^2+r^3}.
		\end{split}\label{new-frequency}
	\end{align}
The above analytic expression for the precession frequency is just a conjecture and lacks a rigorous derivation. However, it agrees well with the exact numerical results.
 As demonstrated in \Cref{newold-w-r-xi0}, no significant deviation appears even in the region $r<1.5M$. \Cref{w1,w} compare the two approximate formulas $\omega_p^u$ and $\omega_p^c$ with the exact numerical results for various model parameters. High precision is obtained for the retrograde orbits for both formulas. For prograde orbits,  $\omega_p^c$ is more accurate when the orbit is very close to the black hole.

\begin{figure*}[htb]
		\includegraphics[width=\textwidth]{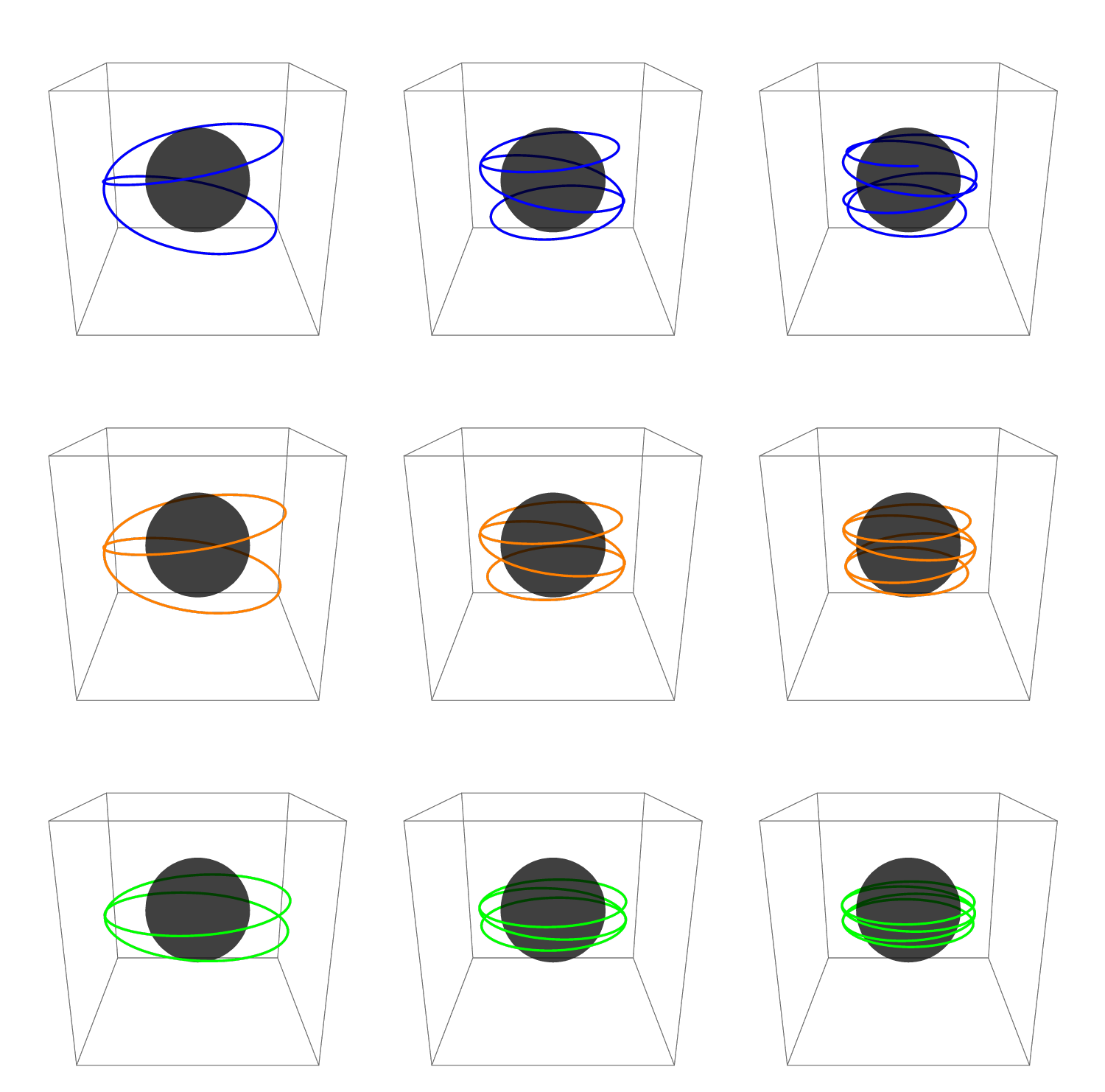}
		\caption{Orbits around an extreme Kerr black hole ($a=M$) corresponding to \Cref{table1}. Black sphere in the center denotes the event horizon.}
		\label{closed}
\end{figure*}

The precession frequency increases as the orbit approaches the black hole. Consider the formula for the precession frequency $\omega_p=\frac{\phi(T_{\theta})-\phi(0)-2\pi}{\tau(T_{\theta})}$. For a titled orbit lies far enough to the black hole, $\phi(T_{\theta})-\phi(0)$ is slightly larger than $2\pi$ and the precession frequency is relatively low. As $a\to M$, the prograde TISCO moves closer to the black hole, and $\phi(T_{\theta})-\phi(0)$ can exceed $4\pi$. When $a=M$, the prograde TISCO with tilt angle below $\xi_{*}$ can approach the event horizon arbitrarily close. Such orbit can acquire very large precession frequency. 
A particularly noteworthy class of orbits that completes several azimuthal periods within one polar oscillation period $T_{\theta}$ satisfies	
	\begin{equation}\label{closecondition}
		\phi(T_{\theta})-\phi(0)=2\pi+2 k \pi   (k=1,2,3\cdots).
	\end{equation}
For $\xi$ below the critical value $\xi_{*}$, arbitrarily large $k$ is possible because the radius of the prograde orbit $r_t$ can approach event horizon $M$ arbitrarily closely. For $\xi>\xi_{*}$, $r_t$ is bounded below and therefore $k$ has an upper limit. We consider such orbits with three different tilt angles around an extreme Kerr black hole ($a=M$). The TISCO radius satisfying \Cref{closecondition} is denoted by $r_{k}$. Numerical values of $r_{k}$ are listed in \Cref{table1}. 
At $\xi=30^{\circ}$, \Cref{function2} gives $r_t\approx 1.29M$, and the numerical value $\phi(T_{\theta})-\phi(0)\approx 7.54\pi$ limits the maximum $k$ to 2. For a given $k$, $r_{k}$ decreases as the tilt angle decreases. 
The orbits listed in \Cref{table1} are shown in \Cref{closed}. Such orbit is distorted on a spherical surface and self-intersects to form a knot: an orbit satisfying $ \phi(T_{\theta})-\phi(0)= 2\pi+2k\pi$ has $k$ nodes. 
	
\begin{table}[h]
		\centering
		\caption{Values of $r_{k}$ for different tilt angles $\xi$ and different values of $k$.}
		\begin{tabular}{cccc}
			\hline\hline
			\diagbox[width=6em, height=3em]{$\xi$}{$r_{k}$}{$k$} & \(1\) & \(2\) & \(3\) \\
			\hline
			\rule{0pt}{2em}	$30.0^{\circ}$ & \(1.7758948 M\) & \(1.4023768 M\) &\(None\) \\
			\rule{0pt}{2em}$24.5^{\circ}$ & \(1.7681482 M\) & \(1.3996672 M\) & \(1.2702904 M\) \\
			\rule{0pt}{2em}$10.0^{\circ}$  & \(1.7497385 M\)  & \(1.3906201 M\) & \(1.2645268 M\) \\
			
			\hline\hline
			\label{table1}
		\end{tabular}
\end{table}	
	
\section{Observational features of hot spots on specific orbits}

In this section, we consider the images of hot spots observed by a distant observer and focus on two cases, the hot spots moving on tilted circular orbits (i.e. spherical orbits) and on spiral orbits. 
For the hot spot model, we follow Ref.\cite{huang2024images}. In the BL coordinate system, the hot spot is modeled as a sphere of constant radius which is also set to be $b = 0.25 M$.
The radiation of the hot spot is isotropic and frequency independent. During the propagation of light from the source to the observer, we take into account the ‌gravitational and Doppler redshift‌. The trajectories of light are calculated with Weierstrass elliptic functions \cite{cieslik2023kerr}. The imaging device is chosen to be  a fisheye camera introduced in \cite{hu2021qed}. 
This camera is treated as a zero-angular-momentum observer, and an orthogonal tetrad at its position is
\begin{align}
	&\hat{e}_{(0)}=\frac{g_{\phi\phi}\partial_{t}-g_{\phi t}\partial_{\phi}}{\sqrt{g_{\phi\phi}\left(g_{\phi t}^{2}-g_{\phi\phi}g_{tt}\right)}},\quad\hat{e}_{(1)}=-\frac{\partial_{r}}{\sqrt{g_{rr}}},\notag \\
	&\hat{e}_{(2)}=\frac{\partial_{\theta}}{\sqrt{g_{\theta\theta}}},\quad\hat{e}_{(3)}=-\frac{\partial_{\phi}}{\sqrt{g_{\phi\phi}}}.
	\label{tetrads}\end{align}
Compared with approximate observation-plane coordinates \cite{luminet1979image}, the above tetrad system provides a more accurate description.

 We assume that the light is not absorbed by the interstellar medium during propagation and is also not affected by the gravitational effects of other astrophysical objects. The ratio $I_{\nu}/\nu^{3}$ is invariant along the ray \cite{lindquist1966relativistic,huang2024images}, so the emitted radiant intensity $I_{\nu_s}$ and observed radiant intensity $I_{\nu_0}$ satisfy
\begin{equation}\label{rate-of-fre}
	\frac{I_{\nu_0}}{\nu_0^3}=\frac{I_{\nu_s}}{\nu_s^3},
\end{equation}
where $\nu_s=-k_{\mu}u_{s}^{\mu}$ is the frequency measured by an observer comoving with the hot spot, and $\nu_0=-k_{\mu}u_{0}^{\mu}$ is that measured by a distant stationary observer. The ratio $g=\nu_0/\nu_s$ is the redshift factor, and $k_{\mu}$ is the photon four-momentum. The emitted intensity $I_{\nu_s}$ is constant in our model, so the observed intensity is governed solely by $g$, i.e., $I_{\nu_0}=g^3 I_{\nu_s} $. 

From the flux recorded across the camera plane, we can determine the centroid position of the hot spot $\vec{x}_c$. In our chosen camera model \cite{hu2021qed}, the flux observed at pixel $(i,j)$ is given by
\begin{equation}	\begin{aligned}F(i,j)&=I_{o}S_{0}\cos\left[2\arctan\left(\frac{1}{N}\tan\left(\frac{\alpha_f}{2}\right)\right.\right]\\
&\times\sqrt{\left(i-\frac{N+1}{2}\right)^{2}+\left(j-\frac{N+1}{2}\right)^{2}}\biggr)\biggr].\end{aligned}
\end{equation}
Here $I_{o}$ is the intensity received by a pixel from the hot spot surface. $S_{0}$ is the area of the pixel. The number of pixels in each direction is $N$ with ($i,j=0,\ldots,N$), and $\alpha_f$ is the field of view of the camera. In analogy with the center-of-mass definition, we have
\begin{equation}\label{position}
	\vec{x}_c=\frac{\sum_{i,j}\vec{x}(i,j)F(i,j)}{\sum_{i,j}F(i,j)},
\end{equation}
where $\vec{x}(i,j)$ is the position vector of the pixel at $(i,j)$, and $\sum_{i,j}F(i,j)$ is the total flux recorded at the centroid $\vec{x}_c$.

Light sources around a black hole may produce primary and higher-order images due to the gravitational lensing in the strong-field regime.
In this work, we focus on the primary images of the hot spot.  As the exposure time increases, fluxes of varying magnitudes are received at different positions on the observation surface. We normalize the fluxes as
\begin{equation}
	F(\vec{x}_c)=\frac{\sum_{i,j}F(i,j)}{\left[\sum_{i,j}F(i,j)\right]_{\max}}.
\end{equation}
${F}(\vec{x}_c)$ evolves between 0 and 1, facilitating the flare identification. 
 
Since the hot spot is in motion and the observer is far from the black hole, the time for light travelling from source to observer must be taken into account when we consider the observational images of the hot spot; otherwise, the images would not reflect the true hot spot position in real time.   
The observation at coordinate time $t_{}$ is an image of the hot spot at coordinate time $t_{} - t_\gamma$, where $t_\gamma$ is the light travelling coordinate time, and for a distant observer, coordinate time $t$ is equal to the proper time of the observer \cite{huang2024images,Chen:2024jkm,baubock2020modeling}. 

In the next two subsections, we investigate the images of hot spot moving on tilted circular orbits and on spiral orbits. In each case, 
the radial and azimuthal coordinates of the observer are $r_{0} = 300 M$ and $\phi_{0} = 0^{\circ}$; the inclination angles are chosen as $\theta_{0} = 25^{\circ}$ and $\theta_{0} = 80^{\circ}$, corresponding to small and large angles, respectively; the rotation parameters of the Kerr black hole are taken as $a = 0.5 M$ and $a = -0.5 M$.

\subsection{Case for tilted circular orbits}
\begin{figure*}[htp]
	\centering
	\includegraphics[width=0.48\textwidth]{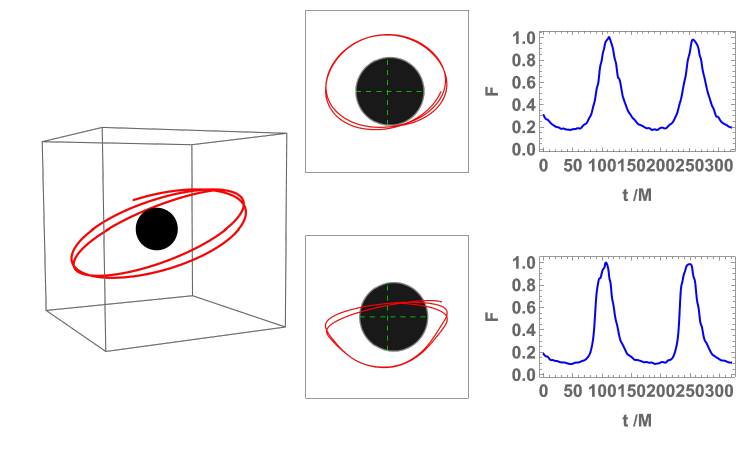}
	\hfill
	\includegraphics[width=0.48\textwidth]{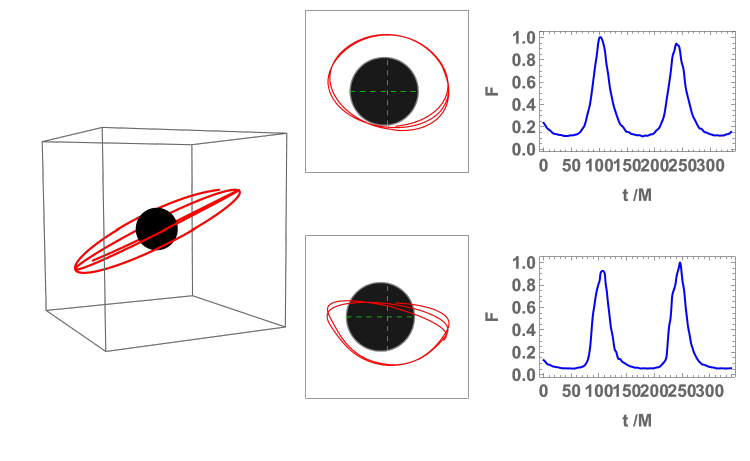}\\[2ex]

	\includegraphics[width=0.48\textwidth]{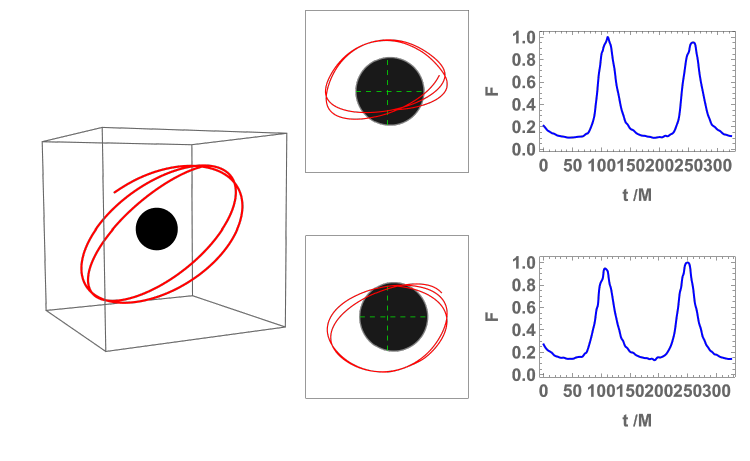}
	\hfill
	\includegraphics[width=0.48\textwidth]{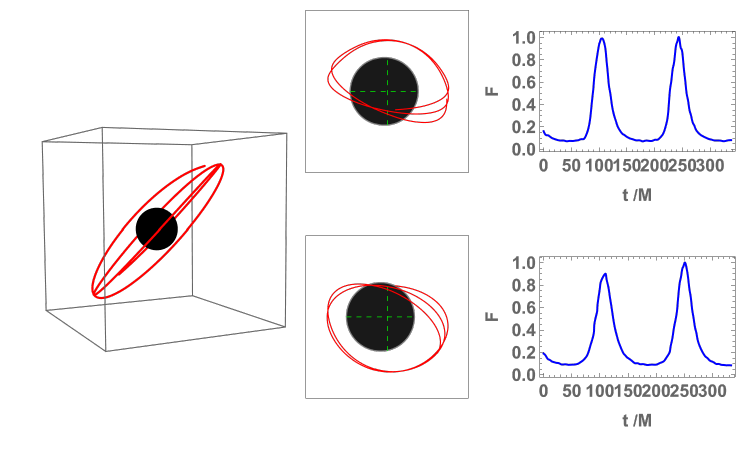}\\[2ex]

	\includegraphics[width=0.48\textwidth]{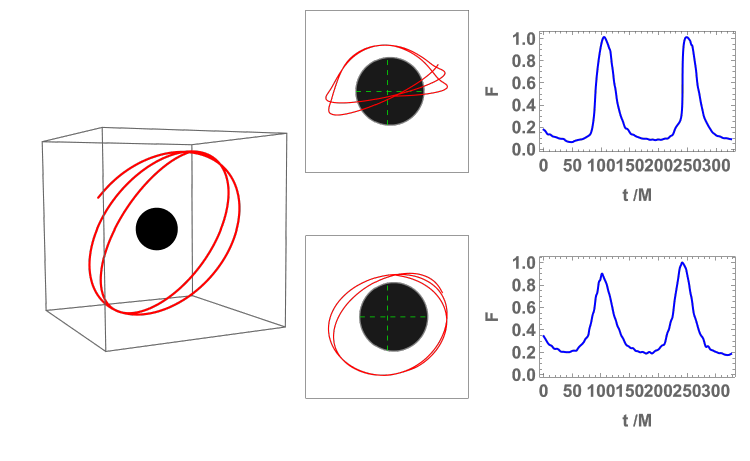}
	\hfill
	\includegraphics[width=0.48\textwidth]{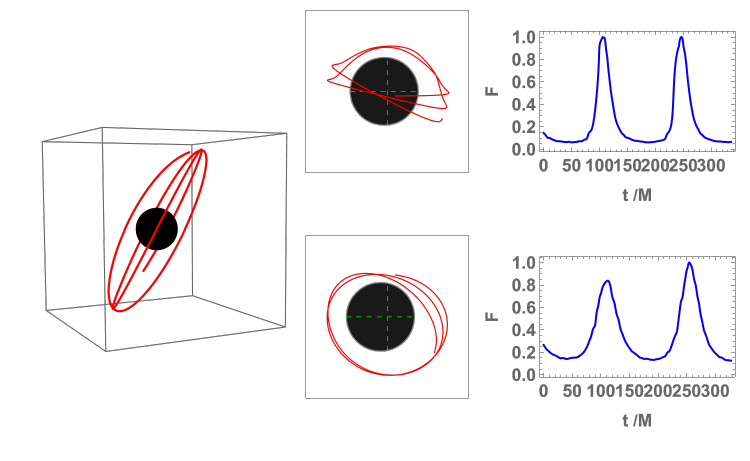}

	\caption{Observed trajectories and fluxes of the hot spot moving on prograde (Left) and retrograde (Right) tilt circular orbits.
For the three sets of images in the left/right column, the tilt angles are $25^{\circ}$, $45^{\circ}$, and $60^{\circ}$ from top to bottom. 
The layout of each set of images is identical.
In each set, the left image shows the hot spot trajectory around the black hole, starting from $\phi = 0^\circ$; the middle images show the observed hot spot trajectories with observation angles $\theta_{0}=25^{\circ}$ (top) and $\theta_{0}=80^{\circ}$ (bottom); the black region is the black hole shadow, and the green line indicates the asymmetry of the shadow; the right images show the corresponding normalized observed flux curves.}
	\label{all}
\end{figure*}

In this subsection, we study the images of hot spot moving on tilted circular orbits with tilt angles $\xi = 25^{\circ}, 45^{\circ}, 60^{\circ}$ and $r = 8 M$; this radius ensures the stability of orbits at all considered inclination angles. Solutions to the general timelike geodesic equations around a Kerr black hole can be expressed in terms of Weierstrass elliptic functions \cite{cieslik2023kerr}, which are used here to numerically calculate the trajectories of the hot spot. 
The angular coordinates of the starting point of the hot spot are $\phi_h^0=0^{\circ}$ and $\theta_h^0=\xi$, and the coordinate time is set to be $t=0$ at this instant. 
Subsequently, its azimuthal coordinate satisfies $\phi_h\mathrm{>}0$.
In \Cref{all}, two sets of figures are shown. The left column corresponds to the hot spot moving on prograde orbits while the right column corresponds to retrograde orbits.
In each panel, the left figure shows the trajectory of the hot spot around the black hole; the middle figures and the right figures show the observed trajectories and normalized fluxes at different inclination angles, respectively. The observed trajectories are significantly impacted by the tilt angles and inclination angles. The Doppler blueshift reaches its maximum when the hot spot moves toward the observer. There are two peaks in each flux image which mark two flares. 
Since we neglect higher-order images, only a single flux peak appears during the period of motion of the hot spot. 
The coordinate time interval between the two successive flares is approximately $150 M$, which is insensitive to the tilt and inclination angles. 
The images for retrograde motion with  $a=-0.5 M$ share similar characteristics with the prograde cases. 
The observed retrograde trajectories and the corresponding prograde ones are almost mirror-symmetric. 
Because the orbital radius is relatively large ($r = 8 M$), the periods of prograde and retrograde motion differ only slightly. Thus, the coordinate time interval between two successive flares is also approximately $150 M$.

\subsection{Case for inspiral orbits}
In this subsection, we study the images of hot spot moving on inspiral orbits in equatorial plane. We first introduce the inspiral orbits in the equatorial plane. A massive particle on the circular orbit falls into the event horizon along a spiral trajectory when subjected to a small perturbation that does not alter its energy or angular momentum. Using conserved quantities and the effective potential, the trajectory equation is given by \cite{mummery2022inspirals}
\begin{align}
	\begin{split}
		\phi(r)&=\lambda_{0}\sqrt{\frac{r}{r_I-r}}+\lambda_{-}\mathrm{tanh}^{-1}\left(\sqrt{\frac{r_{-}}{r}\frac{(r-r_I)}{(r_{-}-r_I)}}\right)\\
		&-\lambda_{+}\mathrm{tanh}^{-1}\left(\sqrt{\frac{r_{+}}{r}\frac{(r-r_I)}{(r_{+}-r_I)}}\right),
	\end{split}
\end{align}
where $r_{-}$ and $r_{+}$ denote the radii of the inner and outer event horizons, respectively, and $r_I$ is the radius of ISCO. The constants $\lambda_{0}$, $\lambda_{+}$, and $\lambda_{-}$ are independent of $r$.

\begin{figure*}[ht]
	\centering
	\subfigure[]{
		\begin{minipage}[t]{0.4\textwidth}
			\centering
			\includegraphics[scale=0.6]{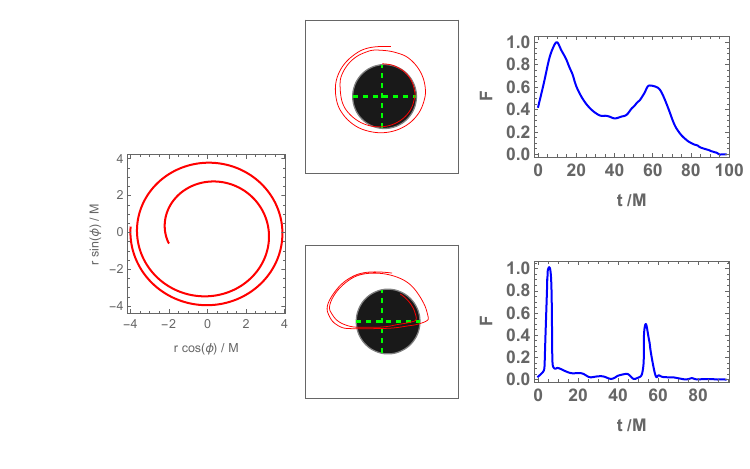}
		\end{minipage}
	}
	\hfill
	\centering
	\subfigure[]{
		\begin{minipage}[t]{0.5\textwidth}
			\centering
			\includegraphics[scale=0.6]{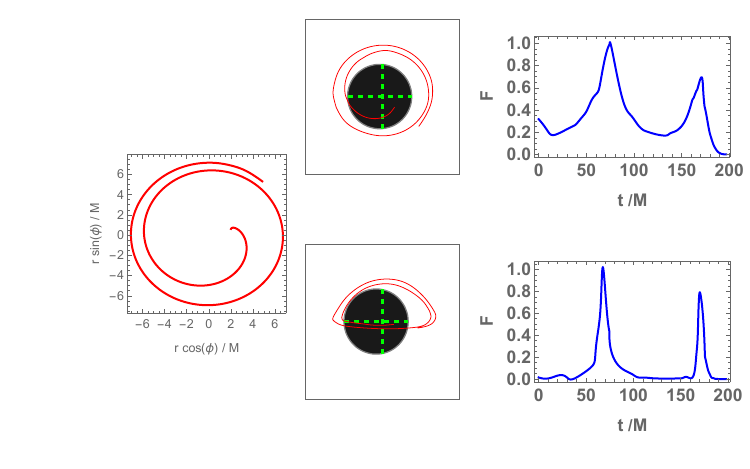}
		\end{minipage}
	}
	\hfill
	\caption{Observed trajectories and fluxes of the hot spot moving on prograde (Left) and retrograde (Right) inspiral orbits in the equatorial plane. The overall layout is the same as in \Cref{all}.}
	\label{inspiral}
\end{figure*}

After leaving the circular orbit , a particle initially spirals inward slowly; the inspiral characteristics only becomes apparent after some time. In \Cref{inspiral}, 
 we show a prograde inspiral orbit with $a = 0.5 M$ and $2.1 M \leq r \leq 4 M$,  and a retrograde inspiral orbit with $a = -0.5 M$ and $2.1 M \leq r \leq 7.2 M$. These parameters ensure the inspiral features while avoid the hot pot reaching the event horizon. 
As expected, the observed orbits of the hot spot are significantly distorted at large inclination angle. The observed retrograde trajectories and the corresponding prograde ones are nearly mirror-symmetric. The curves of the observed fluxes exhibit two peaks because we only consider approximate two periods of the inspiral motion. In each case, the first peak is higher than the second, as the second peak suffers stronger gravitational redshift; after the second flare, which is the last flare before the hot spot falling into the event horizon,  
the observed flux decreases rapidly. The two peaks become sharper for the cases observed at larger inclination angles, where Doppler blueshift significantly increases the flare fluxes \cite{Petterson:1977a,Petterson:1977b,Compere:2021bkk}. The time interval between the two flares for a prograde case is much shorter than that for the corresponding retrograde case; for the cases we consider, the time interval in prograde case is roughly half that in retrograde case.

\section{Summary}
In this work, we propose a method for deriving analytical expressions for the energy and angular momentum of particles moving on tilted circular orbits. 
In physically sensible parameter regime, we obtain approximate expressions relating the black hole spin parameter $a$ and TISCO radius $r_t$ for both prograde and retrograde motions. The approximation agrees well with the numerical result. It is found that there is a critical inclination angle $\xi_{0}=71.2^{\circ}$, above which there are two complementary branches  of approximate expressions relating $a$ and $r_t$ for the retrograde motion. We then prove that the LCO radius  $r_l$ is equal to the photon-sphere radius, and derive an analytical expression relating  $r_l$ and the spin parameter $a$. Similarly, there is a critical inclination angle $\xi_{1}=56.5^{\circ}$, above which there are two complementary branches of expressions relating $a$ and $r_l$ for the retrograde motion.

We also derive a new expression $\omega_p^u$ for the precession frequency of the tilted circular orbit that agrees well with numerical results except for the near-horizon cases with $a \approx M$. This deviation arises because the orbit is no longer a perfect circle even after taking into account the precession in the near-horizon regime. Then a modified formula $\omega_p^c$ for the precession frequency is proposed, which agrees with the numerical results well even for the near-horizon cases. For an extreme Kerr black hole ($a=M$) the TISCO coincides with the event horizon when the inclination angle is below the critical value $\xi_{*}=24.5^{\circ}$. Massive particles can then approach the horizon arbitrarily closely. In the extreme black hole case, we also discuss a family of orbits near the event horizon that complete several full cycles in the azimuthal direction within one polar oscillation period $T_{\theta}$.

We finally consider observational features of hot spots moving on the TISCOs and inspiral orbits. It is found that the tilt angle and the observational inclination angle significantly affect the images of the observed trajectories. However, the time interval between the two consecutive flares is insensitive to these angles. 
Hot spots on inspiral orbits are strongly affected by gravitational redshift. A stronger Doppler effect for larger inclination angle facilitates the detection of the flares.

		

		\bibliography{reference}
		
	\end{document}